\documentclass{ws-ijb}
\usepackage{caption}         
\usepackage{tabularx}          
\usepackage{booktabs}           
\usepackage{multirow}            
\usepackage{makecell}          
\usepackage{amsfonts}           
\usepackage{amsmath}       
\usepackage{amssymb}          
\usepackage{mathtools}          
\usepackage{xcolor}				
\usepackage[sort,compress]{cite}   
\usepackage{url}					
\usepackage[verbose]{hyperref}
\hypersetup{colorlinks=false,allbordercolors=blue,pdfborderstyle={/S/U/W 1}}

\begin{document}

\markboth{Z Wei, et al.}{Mathematical modeling of dual immune checkpoint blockade}

%
\catchline{}{}{}{}{}
%

\title{Mathematical modeling and efficacy analysis of dual immune checkpoint blockade in breast cancer: Combination therapy with anti-PD-L1 and anti-CTLA-4}

\author{Zhifei Wei}

\address{School of Mathematical Sciences, Tiangong University, Tianjin\ 300387, China\\
	\email{2430141424@tiangong.edu.cn} }

\author{Chenghang Li}

\address{School of Mathematical Sciences, Tiangong University, Tianjin\ 300387, China\\
	\email{lichenghang@tiangong.edu.cn} }

\author{Jinzhi Lei\footnote{Corresponding author}}

\address{School of Mathematical Sciences, Tiangong University; \\
Center for Applied Mathematics, Tiangong University,\\
 Tianjin\ 300387, China  \\
	\email{jzlei@tiangong.edu.cn} }

\maketitle


\begin{abstract}
Combination immunotherapy targeting PD-L1 and CTLA-4 has emerged as a promising strategy in treating breast cancer. However, identifying an optimal dosing schedule remains challenging due to nonlinear dynamics within the tumor microenvironment (TME). While preclinical experiments demonstrate the synergy of dual blockade, the distinct functional and temporal roles of these checkpoints are rarely quantified within a unified framework: CTLA-4 regulates early T cell priming, whereas PD-L1 promotes effector T cell exhaustion. In this study, we develop a multiscale mathematical model calibrated against experimental data to characterize the dynamic interactions between these two pathways. The model integrates drug pharmacokinetics, cytokine signaling, and receptor-ligand binding kinetics. Model analyses indicate that coordinated high expression of PD-1 and PD-L1 is the major driver of immune escape, whereas CTLA-4 primarily constrains the magnitude of the initial T cell response. Furthermore, optimization of dosing schedules reveals that therapeutic efficacy critically depends on both administration sequence and dosing intervals. Specifically, sequential administration initiating with anti-CTLA-4 followed by anti-PD-L1 at shorter intervals markedly enhances antitumor immunity and achieves superior tumor regression compared with concurrent dosing. This study establishes a quantitative framework for the rational design of dual checkpoint blockade and provides predictive insights to guide clinical protocol optimization.
\end{abstract}



\newpage

\section{Introduction}
\label{Sec1}

Breast cancer remains the most commonly diagnosed malignancy among women worldwide. Triple-negative breast cancer (TNBC) is an aggressive subtype associated with a poor prognosis and limited targeted treatment options \cite{Giaquinto.CACancerJClin.2024}. Immune checkpoint inhibitors (ICIs) have transformed the landscape of cancer treatment \cite{Harris.NatRevCancer.2024,Gaynor.SeminCancerBiol.2022,Burstein.NEnglJMed.2024}. By blocking inhibitory pathways mediated by programmed cell death protein 1 and its ligand (PD-1/PD-L1) or cytotoxic T lymphocyte associated protein 4 (CTLA-4), ICIs can enhance T cell priming and restore antitumor effector functions \cite{Marin-Acevedo.JHematolOncol.2021,DallOlio.NatRevClinOncol.2022}. Despite these advances, clinical responses to ICI monotherapy in breast cancer remain highly variable and are frequently limited by complex immunosuppressive networks within the tumor microenvironment (TME) \cite{Miguel.CancerCell.2020}. Consequently, combined immune checkpoint blockade (ICB) has been proposed as a strategy to overcome therapeutic resistance. However, determining how best to combine these agents while balancing efficacy and toxicity remains an unresolved challenge that requires quantitative investigation.

The rationale for combining anti-PD-L1 and anti-CTLA-4 therapies is based on their complementary and temporally distinct mechanisms of action \cite{Wei:2017aa,Galassi.CancerCell.2024}. CTLA-4 acts predominantly in secondary lymphoid organs during the initial T cell priming phase. It limits costimulatory signaling by competing with CD28 for the B7 ligands expressed on antigen-presenting cells (APCs), thereby increasing the threshold required for T cell activation \cite{Carreno.AnnuRevImmunol.2002,Wolchok.Oncologist.2008}. By contrast, the PD-1/PD-L1 axis acts mainly within peripheral tissues, including the tumor microenvironment, during the effector phase. The engagement of PD-1 by PD-L1 expressed on tumor and immune cells suppresses T cell proliferation, cytokine production, and cytotoxic activity, thereby promoting a dysfunctional or exhausted phenotype \cite{Topalian.NEnglJMed.2012,Ohaegbulam.TrendsMolMed.2015}. These complementary effects suggest that CTLA-4 blockade can enhance initial T cell priming, whereas PD-L1 blockade can restore antitumor effector functions, potentially producing synergistic tumor control \cite{Pol.CellRes.2018,Boutros.NatRevClinOncol.2016}. However, the temporal interaction between these pathways is highly nonlinear. Concurrent administration may therefore fail to exploit their distinct temporal roles and may also increase the risk of immune-related adverse events. A quantitative understanding of how these mechanisms interact over time is thus essential for optimizing the dosing sequence and interval.

Mathematical modeling provides a powerful framework for dissecting complex biological systems and predicting treatment outcomes \cite{Eftimie.BullMathBiol.2016,Yue.NPJSystBiolAppl.2022,Li.CSIAM-LS.2025}. Over recent decades, approaches ranging from classical ordinary differential equation (ODE) models \cite{Pillis:2005aa,Butner:2021aa,Li.NPJSystBiolAppl.2025} to agent-based models (ABMs) \cite{Mongeon.NPJSystBiolAppl.2024,Zhang.MathBiosciEng.2026,Li.PLoSComputBiol.2026} have provided important insights into tumor and immune dynamics. More recent studies have extended these frameworks to investigate spatial pattern formation, bifurcation structures, evolutionary immune escape, and macrophage reprogramming. Qi et al. \cite{Qi.ProcNatlAcadSciUSA.2026} integrated a reaction-diffusion model with spatial transcriptomic data to identify pattern-associated prognostic biomarkers. Yang et al. \cite{Yang.JMathBiol.2026} performed cusp bifurcation analysis of combination therapy with immune checkpoint inhibitors (ICIs) and CCR2 antagonists. Chen et al. \cite{Chen.CommunBiol.2024} demonstrated that frequency-dependent selection involving neoantigens promotes immune escape and influences the response to immunotherapy. Zhang and Li \cite{Zhang.JTheorBiol.2026b} developed a breast cancer model incorporating dendritic cells, natural killer cells, regulatory T cells, and CD8$^{+}$ T cells. They subsequently applied optimal control theory to design adaptive CD8$^{+}$ T cell injection schedules. Zhang et al. \cite{Zhang.JTheorBiol.2026} modeled tumor and macrophage interactions and identified M1 macrophage infiltration and the timing of the M3 macrophage peak as potential prognostic indicators.
﻿

Recent studies have increasingly focused on mathematical models of specific immunotherapy scenarios. Liao and Watt \cite{Liao.BullMathBiol.2025} quantified the role of adaptive immunity in oncolytic virotherapy combined with anti-PD-1 treatment and identified viral lysis as the dominant mechanism of tumor clearance. Li et al. further evaluated immune checkpoint blockade in combination with anti-FGFR therapy \cite{Li.BullMathBiol.2024}, cancer vaccines \cite{Li.MathBiosci.2026}, or ascorbic acid \cite{Li.IJB.2026}. Xiong et al. \cite{Xiong:2025aa} modeled the combination of an mRNA cancer vaccine and anti-CTLA-4 therapy in breast cancer and optimized its dosing schedule. Gao et al. \cite{Gao.NPJSystBiolAppl.2026} developed a multiscale model of CCL19 and anti-PD-1 therapy in triple-negative breast cancer, showing that baseline immune heterogeneity modulates therapeutic synergy and that administering anti-PD-1 before CCL19 may improve treatment efficacy. Friedman and Siewe \cite{Friedman.BullMathBiol.2020} investigated mechanisms of treatment resistance in melanoma. Wang and Zou \cite{Wang.MathBiosci.2024} characterized biphasic immune recruitment dynamics in prostate cancer.
﻿

Despite these advances, most models examine a single checkpoint inhibitor or combine checkpoint blockade with another therapeutic modality. Few studies have investigated dual checkpoint blockade in breast cancer or incorporated detailed pharmacokinetics and protein binding kinetics to compare sequential and concurrent administration. Integrating these molecular processes with cellular population dynamics therefore remains essential for rigorous optimization of treatment schedules.

To address these challenges, this paper establishes a data-driven, multiscale mathematical model explicitly designed to analyze the synergy of anti-PD-L1 and anti-CTLA-4 combination therapy. Distinct from generic tumor models, our framework: (1) biologically distinguishes the functional roles of CTLA-4 (activation regulation) and PD-L1 (exhaustion regulation); (2) incorporates a detailed cytokine network (IL-2, IFN-$\gamma$, TGF-$\beta$, etc.) that mediates the crosstalk between innate and adaptive immunity; and (3) is calibrated against specific murine experimental data to ensure prognostic reliability. By simulating various dosing protocols, we aim to answer a critical clinical question: Can the efficacy of dual immunotherapy be enhanced solely by optimizing the timing and sequence of administration, without increasing the total dosage? 

The remainder of this article is organized as follows. Section \ref{Sec2} details the construction of the multiscale model, defining the kinetic terms for protein interactions and cell differentiation. Section \ref{Sec3} presents the numerical results, identifies key sensitivity parameters, and analyzes the dosing dependence of synergistic therapy. Finally, Section \ref{Sec4} discusses the clinical implications of our findings and proposes optimized regimens for future trials.

\section{Mathematical model} 
\label{Sec2}

\begin{figure}[htbp]  
	\centering  
	\includegraphics[width= 0.9\textwidth]{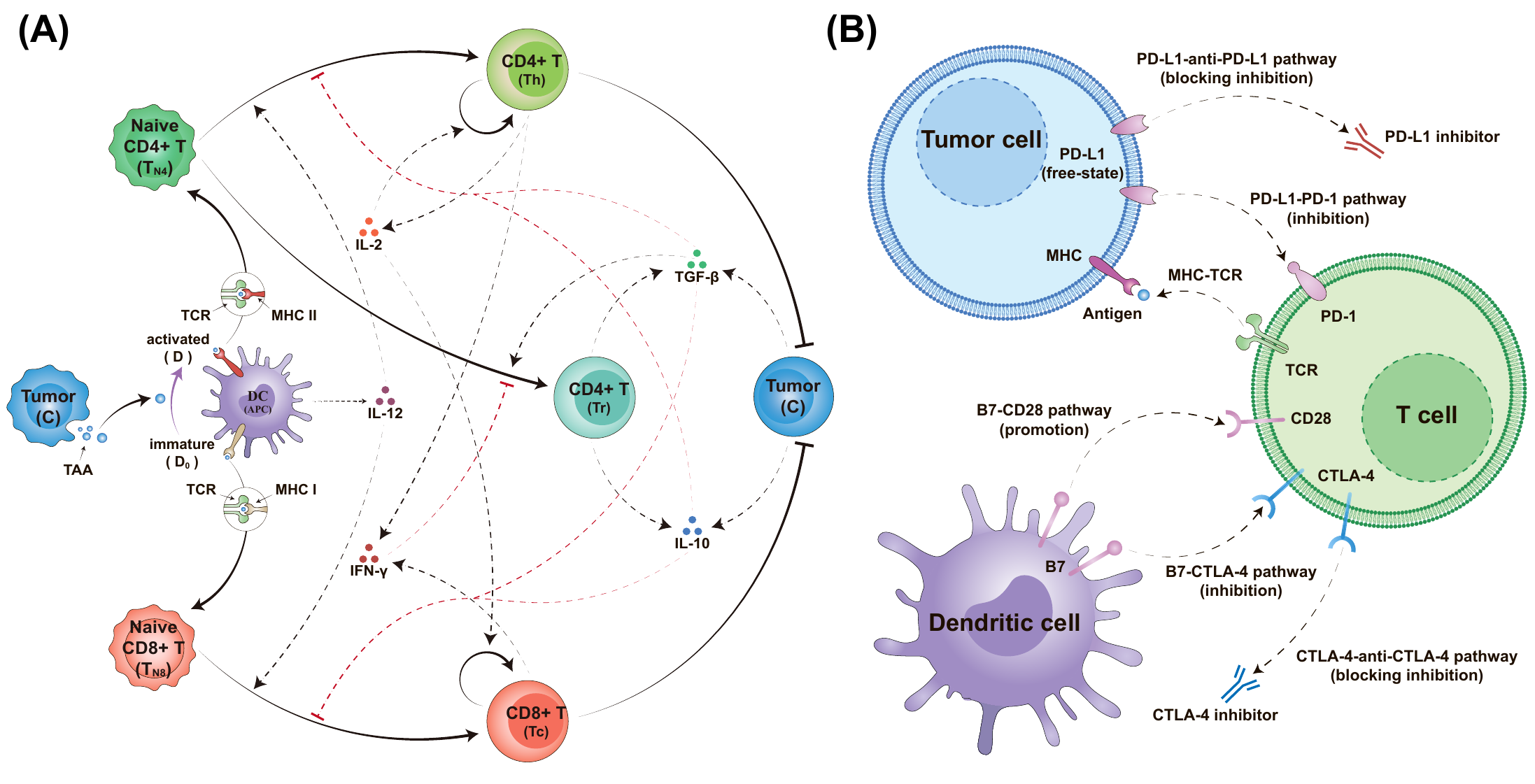}  
	\caption{Schematic of the tumor-immune dynamic regulatory network. (A) Interactions among cells and cytokines within the modeled microenvironment. The solid lines denote cellular evolution;  arrows indicate maturation, differentiation, or proliferation; horizontal bars denote cytotoxic killing. Black dotted lines indicate cytokine production or promotion; red dotted lines indicate inhibition. (B) Molecular mechanisms of the PD-1/PD-L1 and B7/CD28/CTLA-4 pathways regulating T cell activity.  Arrows denote protein-protein binding interactions.}  
	\label{Fig1}    
\end{figure}

In this study, we build a multiscale mathematical model to decode the dynamic regulatory network governing the tumor-immune system (Fig.~\ref{Fig1}A). The model integrates interactions across cellular populations, cytokine environments, and cell surface protein kinetics.

The cellular dynamics begin with antigen-presenting dendritic cells ($D$), which undergo maturation and present processed antigens to naive T cells, thereby initiating specific anti-tumor immune responses \cite{Wculek.NatRevImmunol.2020,Chen.Immunity.2013}. Subsequently, na\"{i}ve CD8+ T cells differentiate into cytotoxic T cells ($T_c$) capable of direct tumor elimination \cite{Giles.Immunity.2023}, while na\"{i}ve CD4+ T cells differentiate into helper T cells ($T_h$) that sustain immune activation, or regulatory T cells ($T_r$) that mediate immune suppression \cite{Zhou.Immunity.2009,Zhu.CellRes.2010}. 

Crucially, T cell activation and proliferation are tightly modulated by immune checkpoint pathways, primarily the PD-1/PD-L1 and B7/CD28/CTLA-4 axes (Fig.~\ref{Fig1}B) \cite{Sun.Immunity.2018,Patsoukis.SciAdv.2020,Sharpe.NatRevImmunol.2002,Salomon.AnnuRevImmunol.2001,Burke.Immunity.2024}. Biologically, these two pathways predominantly operate in distinct spatial compartments: the CTLA-4/B7 interaction largely occurs within secondary lymphoid organs during the priming phase, whereas the PD-1/PD-L1 interaction functions primarily within peripheral tissues (e.g., the tumor microenvironment) during the effector phase. However, to maintain mathematical tractability and focus on the kinetic interplay between concurrent drug administrations, we assume a single-compartment framework in this model. Here, these interactions are treated as occurring simultaneously within a unified system. A quantitative cancer-immunity cycle model, incorporating explicit spatial compartmentalization of these events, is developed in \cite{Li.NPJSystBiolAppl.2025}. 

In our simplified framework, the PD-1/PD-L1 pathway dampens T cell activity by transmitting inhibitory signals \cite{Sun.Immunity.2018,Patsoukis.SciAdv.2020}. In contrast, the B7/CD28/CTLA-4 pathway exhibits a dual regulatory mechanism: (1) CD28 binds to B7 to provide essential costimulatory signals for T cell activation; (2) CTLA-4 competes for B7 binding to generate inhibitory signals, preventing excessive immune overactivation \cite{Sharpe.NatRevImmunol.2002,Salomon.AnnuRevImmunol.2001,Burke.Immunity.2024}. Incorporating the quasi-steady-state assumption and gating regulatory mechanisms, we integrated the rapid kinetics of cell surface proteins into the population-level model to systematically analyze the impact of drug scheduling. The model variables are summarized in Table~\ref{Table1}.

\begin{table}[h]
	\caption{List of variables and their biological descriptions.}
	\centering
	\begin{tabular}{ccc}
		\toprule
		Variable  & Description & Unit\\
		\midrule
		$C$ & Population of tumor cells & cells \\
		$D$ & Population of dendritic cells   & cells \\
		$T_c$ & Population of cytotoxic T cells & cells \\
		$T_h$ & Population of helper T cells & cells \\
		$T_r$ & Population of regulatory T cells & cells \\
		\hline
		$I_2$ & IL-2 concentration & $\text{ng mL}^{-1}$ \\
		$I_{10}$ & IL-10 concentration & $\text{ng mL}^{-1}$ \\
		$I_{12}$ & IL-12 concentration & $\text{ng mL}^{-1}$ \\
		$T_\beta$ & TGF-$\beta$ concentration & $\text{ng mL}^{-1}$ \\
		$I_\gamma$ & IFN-$\gamma$ concentration & $\text{ng mL}^{-1}$ \\
		\hline
		$P$  & PD-1 concentration & $\text{nmol L}^{-1}$ \\
		$L$  & PD-L1 concentration & $\text{nmol L}^{-1}$ \\
		$B$  & B7 concentration & $\text{nmol L}^{-1}$ \\
		$W$  & CD28 concentration & $\text{nmol L}^{-1}$ \\
		$C_4$ & CTLA-4 concentration & $\text{nmol L}^{-1}$ \\
		$Q_1$ & anti-PD-L1 drug concentration & $\text{nmol L}^{-1}$ \\
		$Q_2$ & anti-CTLA-4 drug concentration & $\text{nmol L}^{-1}$ \\
		\bottomrule
	\end{tabular}
	\label{Table1}
\end{table}

\subsection{Cell level: Dynamic changes in cell numbers}

\textbf{Dynamic equation of tumor cells ($C$).}
We assumed that tumor cell growth follows the logistic law, a classical model widely employed to describe cell populations under resource constraints \cite{West.PNAS.2019}. Within the tumor microenvironment (TME), activated T cells serve as the primary effectors of anti-tumor immunity \cite{Giles.Immunity.2023}. Consistent with previous studies \cite{Lai.PNAS.2018, Li.BullMathBiol.2024}, we quantitatively characterized immune-mediated tumor cell clearance using a mass-action killing term. Thus, the dynamics of $C$ are governed by:
\begin{equation}
	\frac{\mathrm{d}C}{\mathrm{d}t} =  \underbrace{\beta_C \left( 1 - \frac{C}{C_M} \right) C }_\text{logistic\ tumor\ growth} - \underbrace{(\eta_{T_c} T_c +\eta_{T_h} T_h )C}_\text{immune-mediated\ killing},
\end{equation}
where $\beta_C$ denotes the intrinsic proliferation rate of tumor cells, ${C_M}$ is the carrying capacity, and $\eta_{T_c}$ and $\eta_{T_h}$ represent the cytotoxic killing rates mediated by $T_c$ and $T_h$, respectively.

\textbf{Dynamic equation of dendritic cells ($D$).} 
Tumor cells trigger the maturation of immature dendritic cells ($D_0$) into mature dendritic cells ($D$) by releasing tumor-associated antigens (TAAs) \cite{Chen.Immunity.2013, Mellman.Immunity.2023}. Mature dendritic cells subsequently perform antigen presentation via the major histocompatibility complex (MHC) \cite{Chen.Immunity.2013, Mellman.Immunity.2023}. We employ Michaelis-Menten kinetics to describe this activation process:
\begin{equation}
	\frac{\mathrm{d}D}{\mathrm{d}t} = \underbrace{\lambda_{DC} \left(\frac{C}{K_C + C} \right) D_0}_\text{activation\ by\ tumor} - \underbrace{d_D D}_\text{death},
\end{equation}
where $D_0$ is treated as a constant source of immature dendritic cells. $\lambda_{DC}$ represents the maximum activation rate, $K_C$ is the half-saturation constant related to tumor antigen abundance, and $d_D$ denotes the death rate of mature dendritic cells. 

\textbf{Dynamic equation of cytotoxic T cells ($T_c$).} 
Cytotoxic T lymphocytes ($T_c$) are critical effectors in the tumor-immune ecosystem, capable of specifically recognizing and eliminating tumor cells \cite{Taniuchi.AnnuRevImmunol.2018,Leun.NatRevCancer.2020}. These cells primarily differentiate from na\"{i}ve CD8+ T cells ($T_{N8}$) \cite{Giles.Immunity.2023,Leun.NatRevCancer.2020}. This differentiation is initiated when T-cell receptors (TCR) on na\"{i}ve CD8+ T cells bind to the peptide-MHC \uppercase\expandafter{\romannumeral1} complexes on dendritic cells  \cite{Chen.Immunity.2013,Mellman.Immunity.2023}, a process we characterize using a Hill function. Cytokine regulation is integral to this dynamic: IL-12 promotes differentiation \cite{Trinchieri.NatRevImmunol.2003}, while IL-10 and TGF-$\beta$ within the TME exert inhibitory effects \cite{Mosser.ImmunolRev.2008,Tripathi.ImmunolRev.2014}. Additionally, IL-2 acts as a growth factor driving $T_c$ proliferation \cite{Spolski.NatRevImmunol.2018}. Crucially, T cell activation is modulated by the PD-1/PD-L1 and B7/CD28/CTLA-4 pathways \cite{Sun.Immunity.2018,Patsoukis.SciAdv.2020,Sharpe.NatRevImmunol.2002,Salomon.AnnuRevImmunol.2001,Burke.Immunity.2024}. Following the framework in \cite{Li.BullMathBiol.2024}, we introduce two regulatory functions: $F(P, L, Q_1)$ describes the inhibitory effect by the PD-1/PD-L1 axis (and its blockade by anti-PD-L1), while $G(W, B, C_4, Q_2)$ quantifies the promotion by the B7/CD28/CTLA-4 axis under anti-CTLA-4 treatment (detailed in Section \ref{sec:2.3}). Consequently, the evolution of $T_c$ is described by:
\begin{equation}
\begin{aligned}
\frac{\mathrm{d}T_c}{\mathrm{d}t} &= \left\{ \underbrace{\kappa_{T_c} \frac{ D^n }{ K_D^n + D^n } }_\text{antigen\ presentation} \times \underbrace{ \frac{ I_{12} }{ K_{ I_{12} } + I_{12} } \times \frac{ K_{T_c I_{10} } }{ K_{T_c I_{10} } + I_{10}} \times \frac{ K_{T_c T_\beta} }{ K_{T_c T_\beta } + T_\beta }}_\text{cytokine\ regulation\ (IL-12,\ IL-10,\ TGF-$\beta$)}  T_{N8} \right.\\ 
&\qquad  \left. + \underbrace{\beta_{T_c I_2} \left( \frac{ I_2 }{ K_{I_2} + I_2 } \right) T_c}_\text{IL-2-induced\ proliferation} \right\}\quad \times \underbrace{F(P, L, Q_1)}_\text{PD-1/PD-L1\ inhibition} \times \underbrace{G(W,B,C_4,Q_2)}_\text{B7/CD28/CTLA-4\ promotion} \\ 
&\qquad - \underbrace{d_{T_c} T_c}_\text{death},
\end{aligned}
\end{equation}
where $K_{I_{12}}$, $K_{I_2}$, and $K_D$ are the half-saturation constants for IL-12, IL-2 and dendritic cells, respectively. $K_{T_c I_{10}}$ and $K_{T_c T_\beta}$ represent the inhibition constants for IL-10 and TGF-$\beta$. $n$ is the Hill coefficient. $\kappa_{T_c}$ is the maximal specific differentiation rate, $\beta_{T_c I_2}$ is the maximum IL-2-induced proliferation rate, and $d_{T_c}$ is the death rate.

\textbf{Dynamic equation of helper T cells ($T_h$).} 
Helper T cells ($T_h$), derived from na\"{i}ve CD4 T cells ($T_{N4}$), play a central role in orchestrating the immune response and can also exhibit direct anti-tumor cytotoxicity \cite{Taniuchi.AnnuRevImmunol.2018}. Differentiation is triggered by the binding of TCRs on na\"{i}ve CD4+ T cells to peptide-MHC complexes on dendritic cells \cite{Chen.Immunity.2013,Mellman.Immunity.2023}.
Similar to $T_c$, this process is enhanced by IL-12 and suppressed by IL-10 and TGF-$\beta$ \cite{Trinchieri.NatRevImmunol.2003,Mosser.ImmunolRev.2008}. Furthermore, $T_h$ cells undergo autocrine proliferation stimulated by IL-2 \cite{Abbas.SciImmunol.2018}. The regulatory effects of the PD-1/PD-L1 and B7/CD28/CTLA-4 pathways are incorporated via the inhibition function $F(P, L, Q_1)$ and the promotion function $G(W, B, C_4, Q_2)$, respectively. The dynamics of $T_h$ are governed by:
\begin{equation}
	\begin{aligned}
		\frac{\mathrm{d}T_h}{\mathrm{d}t} &= \left\{ \underbrace{\kappa_{T_h} \frac{ D^n }{ K_D^n + D^n } }_\text{antigen\ presentation} \times \underbrace{ \frac{ I_{12} }{ K_{ I_{12} } + I_{12} } \times \frac{ K_{T_h I_{10} } }{ K_{T_h I_{10} } + I_{10}} \times \frac{ K_{T_h T_\beta} }{ K_{T_h T_\beta } + T_\beta }}_\text{cytokine\ regulation\ (IL-12,\ IL-10,\ TGF-$\beta$)} T_{N4} \right.\\ 
		&\qquad \left. + \underbrace{\beta_{T_h I_2} \left( \frac{ I_2 }{ K_{I_2} + I_2 } \right) T_h}_\text{IL-2-induced\ proliferation} \right\} \quad \times \underbrace{F(P, L, Q_1)}_\text{PD-1/PD-L1\ inhibition} \times \underbrace{G(W, B, C_4, Q_2)}_\text{B7/CD28/CTLA-4\ promotion}\\ 
		&\qquad - \underbrace{d_{T_h} T_h}_\text{death},
	\end{aligned}
\end{equation}
where parameters $K_{T_h I_{10}}$, $K_{T_h T_\beta}$ represent inhibition constants, $\kappa_{T_h}$ is the maximum differentiation rate, $\beta_{T_h I_2}$ is the proliferation rate, and $d_{T_h}$ is the death rate.

\textbf{Dynamic equation of regulatory T cells ($T_r$).} 
Regulatory T cells ($T_r$) also differentiate from na\"{i}ve CD4+ T cells but serve to maintain immune homeostasis and suppress anti-tumor response within the TME \cite{Taniuchi.AnnuRevImmunol.2018,Plitas.CancerImmunolRes.2016,Tay.CancerCell.2023}. This differentiation lineage is distinctly promoted by TGF-$\beta$ and antagonized by IFN-$\gamma$ \cite{Chen.JExpMed.2003,Ulloa.Nature.1999}. The population dynamics of $T_r$ is modeled as:
\begin{equation}
	\frac{\mathrm{d}T_r}{\mathrm{d}t} =  \underbrace{\kappa_{T_r}  \frac{ D^n }{ K_D^n + D^n }  }_\text{antigen\ presentation}  \times \underbrace{\frac{T_\beta}{ K_{ T_\beta } + T_\beta }} _\text{promotion\ by\  TGF-$\beta$} \times \underbrace{\frac{ K_{T_r I_\gamma} }{ K_{T_r I_\gamma} + I_\gamma} }_\text{inhibition\ by\ IFN-$\gamma$ }T_{N4} - \underbrace{d_{T_r} T_r}_\text{death},
\end{equation}
where $\kappa_{T_r}$ is the differentiation rate, $K_{T_\beta}$ is the half-saturation constant for TGF-$\beta$, $K_{T_r I_\gamma}$ is the inhibition constant for IFN-$\gamma$, and $d_{T_r}$ represents the death rate.

\subsection{Cytokine level: Dynamic changes in protein concentrations}

\textbf{Dynamics of IL-2 ($I_2$).}
IL-2 is predominantly secreted by helper T cells and serves as a critical growth factor, stimulating the proliferation of both helper and cytotoxic T cells \cite{Spolski.NatRevImmunol.2018}. The kinetics of IL-2 are governed by:
\begin{equation}
	\frac{\mathrm{d}I_2}{\mathrm{d}t} =  \underbrace{\delta_{I_2 T_h} T_h}_\text{secretion\ by\ $T_h$} -  \underbrace{d_{I_2} I_2}_\text{degradation},
\end{equation}
where $\delta_{I_2 T_h}$ represents the secretion rate of IL-2 by helper T cells, and $d_{I_2}$ denotes its degradation rate.

\textbf{Dynamics of IL-10 ($I_{10}$).} 
IL-10 is an immunosuppressive cytokine primarily produced by regulatory T cells and tumor cells. It functions by inhibiting the differentiation of helper T cells and cytotoxic T cells \cite{Rubtsov.Immunity.2008, Lai.PNAS.2018}. Its dynamics are modeled as:
\begin{equation}
	\frac{\mathrm{d}I_{10}}{\mathrm{d}t} =  \underbrace{\delta_{I_{10} T_r} T_r}_\text{secretion\ by\ $T_r$} +  \underbrace{\delta_{I_{10} C} C}_\text{secretion\ by\ tumor} - \underbrace{d_{I_{10}} I_{10}}_\text{degradation},
\end{equation}
where $\delta_{I_{10} T_r}$ represents the production rate of IL-10 by regulatory T cells, $\delta_{I_{10} C}$ represents the production rate by tumor cells, and $d_{I_{10}}$ is the degradation rate.

\textbf{Dynamic equation of IL-12 ($I_{12}$).} 
IL-12 is mainly derived from dendritic cells and acts as a pro-inflammatory driver, promoting the differentiation of helper and cytotoxic T cells \cite{Zhu.Blood.2008,Trinchieri.NatRevImmunol.2003}. The concentration changes are described by:
\begin{equation}
	\frac{\mathrm{d}I_{12}}{\mathrm{d}t} = \underbrace{\delta_{I_{12} D} D}_\text{secretion\ by\ $D$} - \underbrace{d_{I_{12}} I_{12}}_\text{degradation},
\end{equation}	
where $\delta_{I_{12} D}$ represents the secretion rate of IL-12 by dendritic cells, and $d_{I_{12}}$ is the degradation rate.

\textbf{Dynamics of TGF-$\beta$ ($T_{\beta}$).} 
Transforming growth factor-$\beta$ (TGF-$\beta$) is secreted by regulatory T cells and tumor cells \cite{Zhu.Blood.2008, Lai.PNAS.2018}. It exerts a dual role: inhibiting the differentiation of effector T cells ($T_h$, $T_c$) while driving the conversion of na\"{i}ve CD4+ T cells into regulatory T cells. Its kinetics are formulated as:
\begin{equation}
	\frac{\mathrm{d}T_\beta}{\mathrm{d}t} = \underbrace{\delta_{T_\beta T_r} T_r}_\text{secretion\ by\ $T_r$} + \underbrace{\delta_{T_\beta C} C}_\text{secretion\ by\ tumor} - \underbrace{d_{T_\beta} T_\beta}_\text{degradation},
\end{equation}
where $\delta_{T_\beta T_r}$ and $\delta_{T_\beta C}$ represent the production rates of TGF-$\beta$ by regulatory T cells and tumor cells, respectively, and $d_{T_\beta}$ denotes the degradation rate.

\textbf{Dynamics of IFN-$\gamma$ ($ I_\gamma $).} 
Interferon-$\gamma$ (IFN-$\gamma$) is primarily released by helper and cytotoxic T cells. It counteracts immunosuppression by inhibiting the differentiation of na\"{i}ve CD4+ T cells into regulatory T cells \cite{Zhu.Blood.2008,Trinchieri.NatRevImmunol.2003,Decker.NatRevImmunol.2005}. The evolution of IFN-$\gamma$ concentration follows:
\begin{equation}
	\frac{\mathrm{d}I_\gamma}{\mathrm{d}t} = \underbrace{\delta_{I_\gamma T_h} T_h}_\text{secretion\ by\ $T_h$} + \underbrace{\delta_{I_\gamma T_c} T_c}_\text{secretion\ by\ $T_c$} - \underbrace{d_{I_\gamma} I_\gamma}_\text{degradation},
\end{equation}
where $\delta_{I_\gamma T_h}$ and $\delta_{I_\gamma T_c}$ represent the production rates of IFN-$\gamma$ by helper T cells and cytotoxic T cells, respectively, and $d_{I_\gamma}$ is the degradation rate.

\subsection{Molecular level: Kinetics of cell surface proteins}
\label{sec:2.3}

\textbf{Kinetics of the PD-1/PD-L1 signaling axis.} 
PD-L1 ($L$) is a critical immune checkpoint ligand expressed on both tumor cells and T cells. The binding of PD-L1 to its receptor PD-1 ($P$) on T cells transmits inhibitory signals that attenuate T cell activation and proliferation, thereby facilitating tumor-immune escape \cite{Sun.Immunity.2018, Patsoukis.SciAdv.2020}. Anti-PD-L1 therapy ($Q_1$) restores anti-tumor immunity by specifically blocking this interaction \cite{Doroshow.NatRevClinOncol.2021}. The total expression levels of PD-L1 and PD-1 are proportional to the abundance of their respective cell populations: 
\begin{equation}
	L = \rho_L \left( T_h + T_c + \varepsilon_C C   \right),
\end{equation}
\begin{equation}
	P = \rho_P \left( T_h + T_c \right),
\end{equation}
where $\rho_L$ and $\rho_P$ represent the average expression density of PD-L1 and PD-1 per cell,  respectively. $\varepsilon_C$ denotes the upregulation factor of PD-L1 expression on tumor cells relative to immune cells \cite{Li.BullMathBiol.2024}.

The reversible binding for free PD-L1 ($L_0$) interacting with PD-1 ($P$) and the inhibitor anti-PD-L1 ($Q_1$) are governed by:
\begin{equation}
	L_0 + P \xrightleftharpoons[\alpha_{P_L}]{\alpha_{L_0P}}  P_L,\quad\text{and}\quad
	L_0 + Q_1   \xrightleftharpoons[\alpha_{Q_L}]{\alpha_{L_0Q_1}}  Q_L.
\end{equation}
The corresponding mass-action equations for the complex formation are:
\begin{equation}
	\frac{\mathrm{d}P_L}{\mathrm{d}t} = \alpha_{L_0 P} L_0 P - \alpha_{P_L}P_L,\quad \text{and}\quad
	\frac{\mathrm{d}Q_L}{\mathrm{d}t} = \alpha_{L_0Q_1} L_0 Q_1 - \alpha_{Q_L}Q_L.
\end{equation}
Here, $\alpha_{L_0 P}$ and $\alpha_{L_0 Q_1}$ are the association rate constants, while $\alpha_{P_L}$ and $\alpha_{Q_L}$ are the dissociation rate constants.

Following \cite{Li.BullMathBiol.2024}, we recognize that protein binding events occur on a timescale orders of magnitude faster than cellular dynamics. Applying the Quasi-Steady-State Approximation (QSSA), we set $\dfrac{\mathrm{d}P_L}{\mathrm{d}t}=0$ and $\dfrac{\mathrm{d}Q_L}{\mathrm{d}t}=0$, expressing the complexes as:
\begin{equation}
	P_L = \alpha_1 L_0 P,\quad \text{and}\quad
	Q_L = \alpha_2 L_0 Q_1,
\end{equation}
where $\alpha_1 = \frac{\alpha_{L_0 P}}{\alpha_{P_L}}$ and $\alpha_2 = \frac{\alpha_{L_0Q_1}}{\alpha_{Q_L}}$ are the affinity constants. Imposing the conservation of mass for PD-L1 ($L = L_0 + P_L + Q_L$), we solve for the free ligand concentration $L_0$:
\begin{equation}
	L_0 = \frac{L}{1 + \alpha_1 P + \alpha_2 Q_1}.
\end{equation}
Substituting this back, the concentration of the immunosuppressive PD-1-PD-L1 complex is:
\begin{equation}
	P_L = \frac{\alpha_1 P L }{1 + \alpha_1 P + \alpha_2 Q_1}.
\end{equation}
Consequently, the inhibition function $F(P, L, Q_1)$, representing the probability of T cell inactivation, is modeled using a Hill-type function:
\begin{equation}
	F(P, L, Q_1) = \frac{K_{PL}}{K_{PL} + P_L}  = \frac{K_{PL}}{K_{PL} + \frac{\alpha_1 P L }{1 + \alpha_1 P + \alpha_2 Q_1}},
\end{equation}
where $K_{PL}$ is the half-saturation constant associated with the PD-1-PD-L1 signal.

The pharmacokinetics of anti-PD-L1 ($Q_1$) are modeled as a multi-dose bolus injection series:
\begin{equation}
	Q_1(t)=\sum_{i=1}^{N}\frac{F_{Q_1}\times \mathrm{[Dose]} \cdot H(t-t_i)}{V_{Q_1}}\times e^{-k_{e_1}(t-t_i)},
\end{equation}
where $F_{Q_1}$ is bioavailability, $V_{Q_1}$ is the volume of distribution, $k_{e_1}$ is the elimination rate constant, and $N$ is the total number of doses. The Heaviside function $H(t-t_i)$ represents the effect after instantaneous administration at time $t_i$, with $H(t-t_i) = 1$ if $t \geq t_i$, and otherwise $H(t - t_i) = 0$.

\textbf{Kinetics of the B7/CD28/CTLA-4 signaling axis.} 
The B7/CD28/CTLA-4 pathway is a pivotal regulator of T cell activation. Effective activation requires a costimulatory signal generated by the binding of CD28 ($W$) on T cells to B7 ($B$) on antigen-presenting cells (APCs). However, CTLA-4 ($C_4$), typically upregulated on activated T cells and constitutively expressed on regulatory T cells, binds to B7 with higher affinity, thereby competitively inhibiting CD28-mediated co-stimulation. The total protein concentrations are approximated by:
\begin{equation}
	W = \rho_W \left( T_h + T_c \right),\quad 
	C_4 = \rho_{C_4} \left( T_h + T_c + \varepsilon_r T_r \right),\quad \text{and}\quad B = \rho_B D,
\end{equation}
where $\rho_W, \rho_{C_4}$ and $\rho_B$ denote the expression densities, $\varepsilon_r$ accounts for the constitutive high expression of CTLA-4 on regulatory T cells. 

We quantify the costimulatory signal intensity using Michaelis-Menten kinetics. In the absence of inhibition, this is given by $G(W,B)=\frac{W\cdot B }{ K_{WB} + W\cdot B }$. To incorporate the competitive inhibition by CTLA-4, we adopt a gating mechanism inspired by \cite{Kirouac.CPTPharmacometricsSystPharmacol.2013}, where CTLA-4 reduces the effective concentration of available B7:
\begin{equation}
	G(W,B,C_4)=\frac{W\cdot \left[B\cdot (1-\frac{ C_4 }{ K_{C_4} + C_4 })\right]} {K_{WB} + W\cdot \left[B\cdot (1-\frac{ C_4 }{ K_{C_4} + C_4 })\right]},
\end{equation}
where $K_{C_4}$ is the half-saturation constant for CTLA-4 binding. Anti-CTLA-4 therapy ($Q_2$) blocks CTLA-4, thereby preventing it from sequestering B7 and restoring the pool of effective B7. Integrating the drug effect, the fractional occupancy of CTLA-4 becomes modified, leading to the final promotion function:
\begin{equation}
	G(W, B, C_4, Q_2) = \frac{W\cdot \left\lbrace B\cdot \left[1-\frac{  C_4 \cdot\left(1-  \sigma_{Q_2}\right) }{ K_{C_4} +  C_4 \cdot\left(1- \sigma_{Q_2} \right) } \right] \right\rbrace } {K_{WB} +W\cdot \left\lbrace B\cdot \left[1-\frac{  C_4 \cdot\left(1- \sigma_{Q_2} \right) }{ K_{C_4} +  C_4 \cdot\left(1- \sigma_{Q_2} \right) } \right] \right\rbrace },
\end{equation}
where $\sigma_{Q_2} = \frac{ Q_2 }{ K_{Q_2} + Q_2 }$ represents the fraction of CTLA-4 bound by the inhibitor, and $K_{Q_2}$ is the drug's half-saturation constant.

The pharmacokinetics for anti-CTLA-4 ($Q_2$) follow a similar decaying exponential profile:
\begin{equation}
	Q_2(t)=\sum_{i=1}^{N}\frac{F_{Q_2}\times \mathrm{[Dose]} \cdot H(t-t_i)}{V_{Q_2}}\times e^{-k_{e_2}(t-t_i)}.
\end{equation}

\subsection{Parameter estimation}

The mathematical model developed in this study incorporates 9 distinct categories of biological parameters. To ensure biological plausibility, we first established the order of magnitude for these parameters based on published literature, as summarized in Table \ref{Table2}. The values adopted in this work were determined by combining three complementary approaches: (i) values reported in the literature for comparable experimental systems; (ii) empirical estimates assigned according to the order of magnitude of the corresponding term in the model---for instance, the half-saturation and inhibition constants of the cytokine and receptor--ligand interactions were chosen so that they fall inside the range spanned by the associated state variables, while the pharmacokinetic parameters were assigned from the dosing practice of the murine experiment; and (iii) calibration against the experimental data of \cite{Lal.BreastCancerRes.2021}, in which 15 key dynamic parameters governing the tumor--immune dynamics were estimated by Monte Carlo-based random sampling with $R^2$-based selection.

The calibration was carried out in five steps. (1) A biologically admissible sampling range was prescribed for each of the 15 parameters, as listed in Table \ref{Table4}. (2) $10^5$ parameter sets were generated by independent uniform random sampling within these ranges. (3) For each parameter set, the model was integrated numerically with a fourth-order Runge--Kutta scheme (time step $0.01$ day) over the observation window of the murine experiment for the four protocols (vehicle, anti-PD-L1, anti-CTLA-4 and the combination), using the same dosing schedule as the experiment (five injections on days $0$, $3.5$, $7$, $10.5$ and $14$). (4) For each protocol, the coefficient of determination $R^2$ between the simulated and the measured tumor burden was evaluated, and the four values were summed to define the objective function. (5) The parameter set maximizing this objective function was adopted as the final estimate. Sampling, integration, and evaluation were carried out in parallel. Since the four protocols share one single parameter set, they were fitted simultaneously, which constrains the admissible combinations more strongly than fitting each protocol separately would.

The values listed in Table \ref{Table3} are the final parameter values used in the simulations, rounded to two decimal places for presentation; the numerical simulations were performed with the full-precision values obtained from the calibration. Except for the 15 parameters listed in Table \ref{Table4}, which were calibrated against the murine data, the remaining parameters labeled ``Estimation'' in Table \ref{Table3} were assigned according to the order of magnitude of the corresponding term in the model or to biological experience. The calibrated parameters are mainly the half-saturation and binding constants of the two checkpoint pathways, together with the corresponding surface protein expression densities and a few key parameters that govern tumor growth and immune-mediated killing; the ranges prescribed for their sampling and the final values obtained are listed in Table \ref{Table4}. The rationale for the estimation of each parameter category is described below.

\textbf{Cell populations and carrying capacity.}
Following \cite{Khalili.JTheorBiol.2023}, the tumor carrying capacity is estimated to be within the order of $10^8-10^9$; accordingly, we set $C_M = 1.62\times10^9$ cells. For the immune components, the initial population of immature dendritic cells is set as $D_0 = 1.94\times 10^7$ cells based on \cite{Chen.MathBiosci.2022}. The baseline abundances of na\"{i}ve CD8+ and CD4+ T cells in the microenvironment are set to $T_{N8} = 9.39\times10^9$ cells and $T_{N4} = 1.88\times10^9$ cells, respectively \cite{Chen.MathBiosci.2022}.

\textbf{Proliferation and maturation rates.}
Based on prior studies \cite{Chen.MathBiosci.2022,Khalili.JTheorBiol.2023, Sardar.CommunNonlinearSci.2023}, the intrinsic tumor proliferation rate falls within the range of $0.3 - 0.7\ \text{day}^{-1}$; we adopted $\beta_C = 0.50\ \text{day}^{-1}$ obtained from the calibration described above, and reported here to two decimal places. The maximum IL-2-induced proliferation rates for cytotoxic and helper T cells are set to $\beta_{T_c I_2} = 3.50\ \text{day}^{-1}$ and $\beta_{T_h I_2} = 5.00\ \text{day}^{-1}$, respectively, consistent with \cite{Friedman.BullMathBiol.2018}. The maturation rate of dendritic cells is taken as $\lambda_{DC} = 3.00\ \text{day}^{-1}$ \cite{Chen.MathBiosci.2022}.

\textbf{Cytotoxicity and natural decay rates.}
The immune-mediated killing rates are estimated to be in the range of $10^{-12} - 10^{-10}$, consistent with \cite{Chen.MathBiosci.2022}. Specifically, we set the killing efficacy of cytotoxic T cells as $\eta_{T_c} = 4.11 \times 10^{-11} \text{ day}^{-1} \text{cell}^{-1}$ and that of helper T cells as $\eta_{T_h} = 3.95 \times 10^{-12} \text{ day}^{-1}\text{cell}^{-1}$, both of which were obtained from the calibration procedure. Cell natural death rates are derived from \cite{Li.BullMathBiol.2024}, \cite{Friedman.BullMathBiol.2018}, and \cite{Lai.PNAS.2018}: $d_{D} = 0.1 \text{ day}^{-1}$ \cite{Lai.PNAS.2018}, $d_{T_c} = 0.18 \text{ day}^{-1}$ \cite{Lai.PNAS.2018}, $d_{T_h} = 0.197 \text{ day}^{-1}$ \cite{Friedman.BullMathBiol.2018}, and $d_{T_r} = 0.1 \text{ day}^{-1}$ \cite{Li.BullMathBiol.2024}.

\textbf{Differentiation rate.}
Differentiation rates of na\"{i}ve T cells into effect lineages typically range from $10^0$ to $10^2$ \cite{Lai.PNAS.2018}. We parameterized the differentiation rates as follows: cytotoxic T cells $\kappa_{T_c} = 27.96 \text{ day}^{-1}$, helper T cells $\kappa_{T_h} = 24.9 \text{ day}^{-1}$, and regulatory T cells $\kappa_{T_r} = 1.5 \text{ day}^{-1}$ \cite{Lai.PNAS.2018}.

\textbf{Cytokine secretion rates.}
Cytokine production rates are estimated within the range of $10^{-10} - 10^{-4} \text{ ng}\mathrm{\ mL}^{-1}\text{day}^{-1}\text{cell}^{-1}$, referencing \cite{Li.BullMathBiol.2024}, \cite{Hao.PNAS.2014}, and \cite{RobertsonTessi.JTheorBiol.2012}. Specific values are set as follows: IL-2 by $T_h$, $\delta_{I_2 T_h} = 1.15\times 10^{-4}$ \cite{Hao.PNAS.2014}; IL-10 by $T_r$, $\delta_{I_{10} T_r} = 1.4 \times 10^{-8}$ \cite{RobertsonTessi.JTheorBiol.2012}; IL-10 by tumor cells, $\delta_{I_{10} C} = 1.3 \times 10^{-10}$ \cite{RobertsonTessi.JTheorBiol.2012}; IL-12 by dendritic cells, $\delta_{I_{12} D} = 9 \times 10^{-7}$ \cite{Li.BullMathBiol.2024}. The production rates for TGF-$\beta$ are $\delta_{T_{\beta} T_r} = 9.24 \times 10^{-10}$ (by $T_r$) \cite{Hao.PNAS.2014} and $\delta_{T_{\beta} C} = 1.10 \times 10^{-7}$ (by tumors) \cite{Li.BullMathBiol.2024}. For IFN-$\gamma$, secretion rates are $\delta_{I_{\gamma} T_h} = 6.5 \times 10^{-8}$ (by $T_h$) and $\delta_{I_{\gamma} T_c} = 2.5\times10^{-7}$ (by $T_c$) \cite{Li.BullMathBiol.2024}.

\textbf{Cytokine degradation rates.}
The turnover of cytokines in the microenvironment is rapid, with degradation rates on the order of $10^{-1} - 10^2\text{ day}^{-1}$ \cite{Li.BullMathBiol.2024, Hao.PNAS.2014, RobertsonTessi.JTheorBiol.2012, Smalley.iScience.2020, Li.Heliyon.2022}. We adopted: $d_{I_2} = 2.376$ \cite{Hao.PNAS.2014}, $d_{I_{10}} = 20$ \cite{RobertsonTessi.JTheorBiol.2012}, $d_{I_{12}} = 0.672$ \cite{Smalley.iScience.2020}, $d_{T_\beta} = 198$ \cite{Li.BullMathBiol.2024}, and $d_{I_\gamma} = 10$ \cite{Li.Heliyon.2022}.

\textbf{Protein expression density and upregulation.}
The biologically plausible ranges for surface protein densities were derived from \cite{Li.BullMathBiol.2024} and \cite{Lai.PNAS.2018}, as summarized in Table~\ref{Table4}. Within these bounds, the baseline densities were determined through the model calibratin procedure: PD-1, $\rho_P = 5.10\times 10^{-7}$; PD-L1, $\rho_L = 1.45\times 10^{-6}$; CD28, $\rho_W = 1.09\times 10^{-6}$; CTLA-4, $\rho_{C_4} = 3.97\times 10^{-6}$; and B7, $\rho_B = 4.91\times 10^{-6}$ (all in $\text{nmol L}^{-1} \text{cell}^{-1}$). To account for the heterogeneity in protein expression across cell types, we introduced upregulation factors following \cite{Li.BullMathBiol.2024}: $\varepsilon_C = 50$ for PD-L1 on tumor cells and $\varepsilon_{r} = 50$ for CTLA-4 on regulatory T cells.

\textbf{Michaelis-Menten and inhibition constants.}
Half-saturation constants governing cell activation are set to $K_C = 1 \times 10^7$ cells \cite{Li.BullMathBiol.2024} and $K_D = 8 \times 10^7$ cells , the latter being assigned empirically from the order of magnitude of the mature dendritic cell population \cite{Mpekris.PNAS.2020}. For the cytokine-mediated interactions, the half-saturation and inhibition constants were assigned empirically, according to the order of magnitude of the corresponding cytokine concentration, so that each constant falls inside the range spanned by the associated state variable: $K_{I_2} = 3 \times 10^5, K_{I_{12}} = 500$, and $K_{T_{\beta}} = 0.05$ (in $\text{ng mL}^{-1}$). The inhibitory constants are: $K_{T_c I_{10}} = 0.9, K_{T_c T_\beta} = 0.03, K_{T_h I_{10}} = 1.1, K_{T_h T_\beta} = 0.05$, and $K_{T_r I_\gamma} = 200$ (in $\text{ng mL}^{-1}$). In the checkpoint pathways, the half-saturation constants are: $K_{PL} = 2.10 \times 10^4\ \text{nmol L}^{-1}$ (PD-1/PD-L1), $K_{WB} = 1.87 \times 10^7\ \text{nmol}^2 \ \text{L}^{-2}$ (CD28/B7), $K_{C_4} = 4.97 \times 10^4\ \text{nmol L}^{-1}$ (CTLA-4), and $K_{Q_2} = 10.68\ \text{nmol L}^{-1}$ (anti-CTLA-4).

\textbf{Other kinetic and pharmacokinetic parameters.}
The Hill coefficient $n$, regulating the steepness of the response curve, is set to $4$, within the typical biological range \cite{Pei.JTheorBiol.2023, Khalili.JTheorBiol.2023}. Following \cite{Li.BullMathBiol.2024}, the complex formation ratios are $\alpha_1 = 53.62$ and $\alpha_2 = 3.24 \times 10^4$. The pharmacokinetic parameters were assigned empirically, from the typical profiles of monoclonal antibodies and from the dosing practice of the murine experiment \cite{Lal.BreastCancerRes.2021}: for anti-PD-L1 ($F_{Q_1} = 0.8, V_{Q_1} = 2 \text{ L}, k_{e_1} = 1 \text{ day}^{-1}$) and anti-CTLA-4 ($F_{Q_2} = 0.8, V_{Q_2} = 2 \text{ L}, k_{e_2} = 0.9 \text{ day}^{-1}$).

\begin{table}[htbp]
	\centering
	\scriptsize
	\renewcommand{\arraystretch}{1.75}
	\caption{Parameter sets and corresponding order of magnitudes.}
	\begin{tabular}{c|l|l|l|c}
		\toprule
		Set & Description &  Range & Units&Reference \\
		\midrule
		Cell & Initial cell population & $10^7-10^9$ &cells & \cite{Khalili.JTheorBiol.2023, Chen.MathBiosci.2022}\\
		$\beta_{i}$ & Intrinsic proliferation rates & $10^{-1}-1$ & $\text{day}^{-1}$ & \cite{Khalili.JTheorBiol.2023, Sardar.CommunNonlinearSci.2023}\\
		$\beta_{ip}$ & Cytokine-induced proliferation rates & $1-10$ & $\text{day}^{-1}$ & 	\cite{Chen.MathBiosci.2022}\\
		$\lambda_{ij}$ & Cell maturation rates & $1-10$ &$\text{day}^{-1}$& \cite{Chen.MathBiosci.2022}	\\
		$\eta_{i}$ & Tumor cytotoxicity rates & $10^{-12}-10^{-11}$ &$\text{day}^{-1}\text{cell}^{-1}$& \cite{Chen.MathBiosci.2022}	\\
		$d_i$ & Cell death rates & $10^{-1}-1$ &$\text{day}^{-1}$ & \cite{Li.BullMathBiol.2024,Friedman.BullMathBiol.2018,Lai.PNAS.2018},\\
		$\kappa_i$ & Differentiation rates  & $1-10^2$ & $\text{day}^{-1}$ &  \cite{Lai.PNAS.2018} \\	
		$\delta_{pi}$ & Cytokine secretion rates & $10^{-10}-10^{-4}$ & $\text{ng mL}^{-1}\text{day}^{-1}\text{cell}^{-1}$& \cite{Li.BullMathBiol.2024, Hao.PNAS.2014, RobertsonTessi.JTheorBiol.2012} \\
		$d_p$ & Cytokine degradation rates $p$ & $10^{-1}-10^2$ & $\text{day}^{-1}$ & \cite{Li.BullMathBiol.2024, Hao.PNAS.2014, RobertsonTessi.JTheorBiol.2012, Smalley.iScience.2020, Li.Heliyon.2022}\\
		$\rho_q$ & Surface protein expression density & $10^{-7}-10^{-6}$ & $\text{nmol L}^{-1}\text{cell}^{-1}$ & \cite{Li.BullMathBiol.2024} \\
		$\varepsilon_i$ & Protein upregulation factors & $10-10^2$ &-& \cite{Li.BullMathBiol.2024, Lai.PNAS.2018}\\	
		$K_i$ & Cellular half-saturation constants & $10^7-10^8$ & cells & \cite{Li.BullMathBiol.2024, Mpekris.PNAS.2020}	\\
		$K_p$ & Cytokine half-saturation constants & $10^{-2}-10^5$ & $(\text{nmol}\ \text{L}^{-1})^m $  & \cite{Li.BullMathBiol.2024}	\\
		$K_{ip}$ & Inhibition constants & $10^{-2}-10^2$ & $\text{nmol}\ \text{L}^{-1}$  & Estimation  \\
		$K_q$  &  Protein binding constants & $10-10^4$ &$\text{nmol}\ \text{L}^{-1}$ & Estimation\\
		$K_{st}$ & Complex formation constants & $10^7-10^8$ & $\text{nmol}\ \text{L}^{-1}$& Estimation\\ 
		\bottomrule
	\end{tabular}
	\label{Table2}
\end{table}

\begin{table}[htbp]
	\tiny
	\centering
	\renewcommand{\arraystretch}{1.25}
	\caption{List of model parameters and system initial values.}
	\begin{tabular}{c|l|l|l|c}
		\toprule
		Symbol & Description & Value & Units & Reference\\
		\midrule
		\multicolumn{5}{l}{\textbf{Initial Conditions}}\\
		\hline
		$C(0)$   & Initial tumor load & $8.00\times 10^6$ & cells & Estimation\\
		$D(0)$   & Initial dendritic cells & $3.10\times 10^8$ & cells & \cite{Chen.MathBiosci.2022}\\
		$T_c(0)$ & Initial cytotoxic T cells  & $8.04\times 10^8$ &cells & \cite{Chen.MathBiosci.2022}\\
		$T_h(0)$ & Initial helper T cells  & $9.50\times 10^8$ & cells & \cite{Li.BullMathBiol.2024} \\
		$T_r(0)$ & Initial regulatory T & $6.21\times 10^8$ & cells & \cite{Chen.MathBiosci.2022}\\ \hline
		\multicolumn{5}{l}{\textbf{Cellular Dynamics Parameters}}\\
		\hline
		$C_M$ & Tumor carrying capacity  & $1.62 \times 10^9$ & cells &  Estimation \\
		$D_0$ &  Source of immature DCs & $1.94 \times 10^7$ &cells & \cite{Chen.MathBiosci.2022}\\
		$T_{N8}$ & Na\"{i}ve CD8+ T cell pool  & $9.39 \times 10^9$ &cells & \cite{Chen.MathBiosci.2022}\\
		$T_{N4}$ & Na\"{i}ve CD4+ T cell pool  & $1.88 \times 10^9$ &cells & \cite{Chen.MathBiosci.2022}\\
		\hline
		$\beta_C$ & Tumor proliferation rate   & $0.50$ & $\text{day}^{-1}$ & Estimation \\ 
		$\beta_{T_c I_2}$ & $T_c$ proliferation rate (IL-2 driven) & $3.50$ & $\text{day}^{-1}$ & \cite{Friedman.BullMathBiol.2018}\\
		$\beta_{T_h I_2}$ & $T_h$ proliferation rate (IL-2 driven)   & $5.00$ & $\text{day}^{-1}$ & \cite{Friedman.BullMathBiol.2018} \\
		\hline		
		$\lambda_{DC}$ &  DC activation rate & $3.00$ & $\text{day}^{-1}$ & \cite{Chen.MathBiosci.2022}\\
		\hline
		$\eta_{T_c}$ & Tumor killing rate by $T_c$  & $4.11\times 10^{-11}$ & $\text{day}^{-1}\text{cell}^{-1}$ & Estimation \\
		$\eta_{T_h}$ & Tumor killing rate by $T_h$  & $3.95\times 10^{-12}$ & $\text{day}^{-1}\text{cell}^{-1}$ & Estimation \\
		\hline
		$d_D$ & DC death rate  & $0.1$ & $\text{day}^{-1}$ & \cite{Lai.PNAS.2018} \\
		$d_{T_c}$ & $T_c$ death rate  & $0.18$ & $\text{day}^{-1}$ &\cite{Lai.PNAS.2018} \\
		$d_{T_h}$ & $T_h$ death rate  & $0.197$ & $\text{day}^{-1}$ & \cite{Friedman.BullMathBiol.2018}\\
		$d_{T_r}$ & $T_r$  death rate   & $0.1$ & $\text{day}^{-1}$ & \cite{Li.BullMathBiol.2024}\\
		\hline
		$\kappa_{T_c}$ & $T_c$ differentiation rate & $27.96$ & $\text{day}^{-1}$ & \cite{Lai.PNAS.2018}\\
		$\kappa_{T_h}$ & $T_h$ differentiation rate & $24.9$ & $\text{day}^{-1}$ & \cite{Lai.PNAS.2018} \\
		$\kappa_{T_r}$ & $T_r$ differentiation rate & $1.5$ & $\text{day}^{-1}$ & \cite{Lai.PNAS.2018} \\
		\hline
		\multicolumn{5}{l}{\textbf{Cytokine Kinetics}}\\
		\hline
		$\delta_{I_2 T_h}$ & IL-2 secretion by $T_h$  & $1.15\times 10^{-4}$ & $\text{ng mL}^{-1} \text{day}^{-1} \text{cell}^{-1} $ & \cite{Hao.PNAS.2014}  \\
		$\delta_{I_{10} T_r}$ & IL-10 secretion by $T_r$  & $1.4\times 10^{-8}$ & $\text{ng mL}^{-1} \text{day}^{-1} \text{cell}^{-1} $ & \cite{RobertsonTessi.JTheorBiol.2012}  \\	
		$\delta_{I_{10} C}$ & IL-10 secretion by $C$  & $1.3\times 10^{-10}$ & $\text{ng mL}^{-1} \text{day}^{-1} \text{cell}^{-1} $ & \cite{RobertsonTessi.JTheorBiol.2012}  \\	
		$\delta_{I_{12} D}$ & IL-12 secretion by $D$  & $9\times 10^{-7}$ & $\text{ng mL}^{-1} \text{day}^{-1} \text{cell}^{-1} $ & \cite{Li.BullMathBiol.2024}  \\	
		$\delta_{T_\beta T_r}$ & TGF-$\beta$ secretion by $T_r$  & $9.24\times 10^{-10}$ & $\text{ng mL}^{-1} \text{day}^{-1} \text{cell}^{-1} $ &  \cite{Hao.PNAS.2014}\\	
		$\delta_{T_\beta C}$ & TGF-$\beta$ secretion by $C$  & $1.10\times 10^{-7}$ & $\text{ng mL}^{-1} \text{day}^{-1} \text{cell}^{-1} $ & \cite{Li.BullMathBiol.2024} \\	
$\delta_{I_\gamma T_h}$ & IFN-$\gamma$ secretion by $T_h$  & $6.5\times 10^{-8}$ & $\text{ng mL}^{-1} \text{day}^{-1} \text{cell}^{-1} $ & \cite{Li.BullMathBiol.2024}  \\
		$\delta_{I_\gamma T_c}$ & IFN-$\gamma$ secretion by $T_c$  & $2.5\times 10^{-7}$ & $\text{ng mL}^{-1} \text{day}^{-1} \text{cell}^{-1} $ & \cite{Li.BullMathBiol.2024}  \\	
		\hline
		$d_{I_2}$ & IL-2 degradation rate  & $2.376$ & $\text{day}^{-1}$ & \cite{Hao.PNAS.2014} \\
		$d_{I_{10}}$ & IL-10 degradation rate  & $20$ & $\text{day}^{-1}$ & \cite{RobertsonTessi.JTheorBiol.2012} \\
		$d_{I_{12}}$ & IL-12 degradation rate & $0.672$ & $\text{day}^{-1}$ & \cite{Smalley.iScience.2020} \\
		$d_{T_\beta}$ & TGF-$\beta$ degradation rate  & $198$ & $\text{day}^{-1}$ & \cite{Li.BullMathBiol.2024} \\
		$d_{I_\gamma}$ & IFN-$\gamma$ degradation rate  & $10$ & $\text{day}^{-1}$ & \cite{Li.Heliyon.2022} \\
		\hline
		\multicolumn{5}{l}{\textbf{Molecular Interactions}}\\
		\hline		
		$K_C$ & Half-saturation: tumor cells & $1\times 10^7$ & cells & \cite{Li.BullMathBiol.2024} \\
		$K_D$ & Half-saturation: dendritic cells  & $8\times 10^7$ & cells & Estimation \\
		$K_{I_2}$ & Half-saturation:  IL-2  & $3\times 10^5$ & $\text{ng mL}^{-1}$ & Estimation \\
		$K_{I_{12}}$ & Half-saturation: IL-12  & $500$ & $\text{ng mL}^{-1}$ & Estimation \\
		$K_{T_\beta}$ & Half-saturation: TGF-$\beta$  & $0.05$ & $\text{ng mL}^{-1}$ & Estimation \\
		$K_{T_c I_{10}}$ & Inhibition of $T_c$ by IL-10  & $0.9$ & $\text{ng mL}^{-1}$ & Estimation\\
		$K_{T_c T_\beta}$ & Inhibition of $T_c$ by TGF-$\beta$  & $0.03$ & $\text{ng mL}^{-1}$ & Estimation \\
		$K_{T_h I_{10}}$ & Inhibition of $T_h$ by IL-10  & $1.1$ & $\text{ng mL}^{-1}$ & Estimation \\
		$K_{T_h T_\beta}$ & Inhibition of $T_h$ by TGF-$\beta$  & $0.05$ & $\text{ng mL}^{-1}$ & Estimation \\
		$K_{T_r I_\gamma}$ & Inhibition of $T_r$ by IFN-$\gamma$  & $200$ & $\text{ng mL}^{-1}$ & Estimation \\
		\hline
		$K_{PL}$ &  Half-saturation: PD-1 and PD-L1  & $2.10\times 10^4$ & $\text{nmol L}^{-1}$ & Estimation \\
		$K_{WB}$ &  Half-saturation constant: CD28 and B7 & $1.87\times 10^7$ & $\text{nmol}^2\ \text{L}^{-2}$ & Estimation \\
		$K_{C_4}$ &  Half-saturation constant: CTLA-4    & $4.97\times 10^4$ & $\text{nmol L}^{-1}$ & Estimation \\
		$K_{Q_2}$ & Half-saturation constant: anti-CTLA-4  & $10.68$ & $\text{nmol L}^{-1}$ & Estimation \\
		\hline
		$\rho_P $ & PD-1 expression density  & $5.10\times 10^{-7}$ & $\text{nmol L}^{-1} \text{cell}^{-1}$ & \cite{Li.BullMathBiol.2024} \\
		$\rho_L $ & PD-L1 expression density  & $1.45\times 10^{-6}$ & $\text{nmol L}^{-1} \text{cell}^{-1}$ & \cite{Li.BullMathBiol.2024} \\
		$\rho_W $ & CD28 expression density & $1.09\times 10^{-6}$ & $\text{nmol L}^{-1} \text{cell}^{-1}$ & Estimation \\
		$\rho_{C_4} $ & CTLA-4 expression density  & $3.97\times 10^{-6}$ & $\text{nmol L}^{-1} \text{cell}^{-1}$ & \cite{Lai.PNAS.2018}\\
		$\rho_B $ & B7 expression density & $4.91\times 10^{-6}$ & $\text{nmol L}^{-1} \text{cell}^{-1}$ & \cite{Lai.PNAS.2018} \\
		\hline
		$\varepsilon_C$ &  PD-L1 upregulation (Tumor)& $50$ &-& \cite{Storey.Frontphysiol.2020} \\
		$\varepsilon_{T_r}$ & CTLA-4 upregulation ($T_r$)  & $50$ &-& Estimation \\
		$\alpha_1$ & PD-1-PD-L1 equilibrium constant  & $53.62$ & $\text{L nmol}^{-1}$ & \cite{Li.BullMathBiol.2024} \\
		$\alpha_2$ &  PD-L1-anti-PD-L1 equilibrium constant & $3.24\times 10^4$ & $\text{L nmol}^{-1}$ & \cite{Li.BullMathBiol.2024}\\
		$n$ & Hill coefficient  & 4 &-& Estimation\\
		\hline
		\multicolumn{5}{l}{\textbf{Pharmacokinetics}}\\
		\hline
		$F_{Q_1}$ &  Bioavailability (anti-PD-L1)  & $0.8$ &-& Estimation \\
		$V_{Q_1}$ & Volume of dist. (anti-PD-L1)  & $2$ & L & Estimation \\
		$k_{e_1}$  & Elimination rate (anti-PD-L1)  & $1$ & $\text{day}^{-1}$ & Estimation \\
		$F_{Q_2}$ &  Bioavailability (anti-CTLA-4) & $0.8$ &-& Estimation \\
		$V_{Q_2}$ & Volume of dist. (anti-CTLA-4)  & $2$ & L & Estimation \\
		$k_{e_2}$  & Elimination rate (anti-CTLA-4)  & $0.9$ & $\text{day}^{-1}$ & Estimation \\
		\bottomrule
	\end{tabular}
	\label{Table3}
\end{table}

\begin{table}[htbp]
	\footnotesize
	\centering
	\renewcommand{\arraystretch}{1.2}
	\caption{Ranges and values of the parameters estimated by the Monte Carlo method.}
	\begin{tabular}{c|l|l|c}
		\toprule
		Parameter & Sampling range & Final value & Units\\
		\midrule
		$\beta_C$ & $[0.45,\ 0.70]$ & $0.50$ & $\text{day}^{-1}$ \\
		$C_M$ & $[3.0\times10^8,\ 2.0\times10^9]$ & $1.62\times10^9$ & cells \\
		$\eta_{T_c}$ & $[3.5,\ 5.5]\times 10^{-11}$ & $4.11\times10^{-11}$ & $\text{day}^{-1}\text{cell}^{-1}$ \\
		$\eta_{T_h}$ & $[3.5,\ 5.5]\times 10^{-12}$ & $3.95\times10^{-12}$ & $\text{day}^{-1}\text{cell}^{-1}$ \\
		$\rho_P$ & $[0.50,\ 2.00]\times 10^{-6}$ & $5.10\times10^{-7}$ & $\text{nmol L}^{-1}\text{cell}^{-1}$ \\
		$\rho_L$ & $[1.25,\ 5.00]\times 10^{-6}$ & $1.45\times10^{-6}$ & $\text{nmol L}^{-1}\text{cell}^{-1}$ \\
		$\rho_W$ & $[1.00,\ 4.00]\times 10^{-6}$ & $1.09\times10^{-6}$ & $\text{nmol L}^{-1}\text{cell}^{-1}$ \\
		$\rho_{C_4}$ & $[1.25,\ 4.98]\times 10^{-6}$ & $3.97\times10^{-6}$ & $\text{nmol L}^{-1}\text{cell}^{-1}$ \\
		$\rho_B$ & $[1.63,\ 6.50]\times 10^{-6}$ & $4.91\times10^{-6}$ & $\text{nmol L}^{-1}\text{cell}^{-1}$ \\
		$K_{PL}$ & $[3.0\times10^3,\ 6.0\times10^4]$ & $2.10\times10^4$ & $\text{nmol L}^{-1}$ \\
		$K_{WB}$ & $[1.70,\ 2.00]\times 10^{7}$ & $1.87\times10^7$ & $\text{nmol}^2\ \text{L}^{-2}$ \\
		$K_{C_4}$ & $[1.0,\ 5.0]\times 10^{4}$ & $4.97\times10^4$ & $\text{nmol L}^{-1}$ \\
		$K_{Q_2}$ & $[10,\ 30]$ & $10.68$ & $\text{nmol L}^{-1}$ \\
		$\alpha_1$ & $[40,\ 60]$ & $53.62$ & $\text{L nmol}^{-1}$ \\
		$\alpha_2$ & $[2.5,\ 3.5]\times 10^{4}$ & $3.24\times10^4$ & $\text{L nmol}^{-1}$ \\
		\bottomrule
	\end{tabular}
	\label{Table4}
\end{table}

\section{Results}
\label{Sec3}

\subsection{Model verification based on experimental data and parameter sensitivity analysis}

To investigate the dynamics of tumor evolution and the variations in the tumor microenvironment under different treatment strategies, we construct a multiscale mathematical model. This model integrates the interactions between tumor cells, antigen-presenting cells, and T cell subsets, focusing on the dynamic interplay of the two key immune regulatory pathways: PD-1/PD-L1 and B7/CD28/CTLA-4. To validate the model, we performed numerical simulations calibrated against data from a murine experimental protocol \cite{Lal.BreastCancerRes.2021}. To enable a direct comparison between the simulation results (cell count) and the experimental data (tumor volume), we applied the following conversion formula: $N = V \times \rho$. Here, $N$ represents the cell count (unit: cells), $V$ represents the tumor volume (unit: $\mathrm{mm^3}$), and $\rho$ represents the tumor cell density (unit: $\mathrm{cells/mm^3}$). Following \cite{Li.BullMathBiol.2024}, we set $\rho = 8\times 10^4 \mathrm{cells/mm^3}$.

We employed the coefficient of determination, $R^2$, to quantify the goodness of fit between the simulation results and the experimental data:
\begin{equation}
	R^2 = 1 - \frac{\textrm{RSS}}{\textrm{TSS}} = 1-\frac{\sum_{i=1}^{n} (y_i-\hat{y}_i)^2}{\sum_{i=1}^{n} (y_i-\bar{y})^2}, 
\end{equation}
where $\textrm{RSS}$ is the residual sum of squares, representing the discrepancy between the model predictions and observed values; $\textrm{TSS}$ is the total sum of squares, reflecting the variance in the observed data; $y_i$ is the observed value of the $i$-th sample, $\bar{y}$ is the mean of observed data, and $\hat{y}_i$ is the model-predicted value.

\begin{figure}[htbp] 
	\centering
	\includegraphics[width=0.95\textwidth]{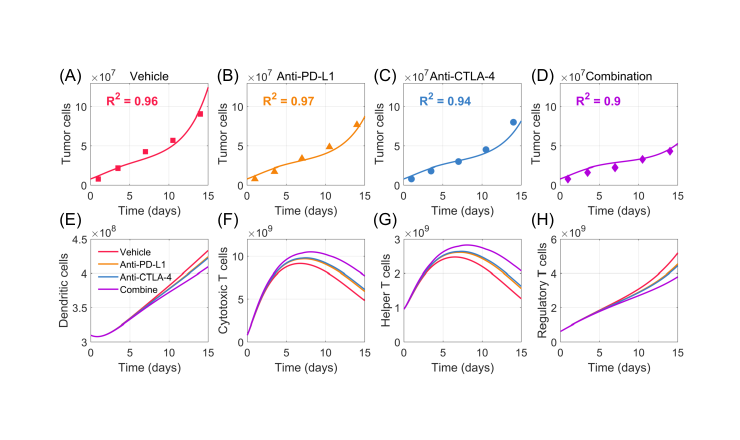}  
	\caption{Dynamic evolution of tumor burden and immune components under different treatment strategies: (A) Control group, (B) Anti-PD-L1 treatment, (C) Anti-CTLA-4 treatment, and (D) Combination therapy (Anti-PD-L1/CTLA-4). Solid lines represent model simulation results. Symbols (squares, triangles, circles, and rhombuses) represent experimental data points from \protect\cite{Lal.BreastCancerRes.2021}. The coefficient of determination ($R^2$) quantifies the goodness of fit. (E-H) Dynamics of immune cell populations: Dendritic cells (E), Cytotoxic T cells (F), Helper T cells (G), and Regulatory T cells (H) under different treatment protocols.}
	\label{Fig2}
\end{figure}

The numerical simulations yielded $R^2$ values of 0.96, 0.97, 0.94, and 0.90 for the control, anti-PD-L1, anti-CTLA-4, and combined anti-PD-L1/CTLA-4 treatment groups, respectively (Fig.~\ref{Fig2}A--D). These simulation results demonstrate that the proposed model accurately captures tumor evolutionary dynamics under various therapeutic interventions. Furthermore, the simulations reveal that monotherapy with either anti-PD-L1 or anti-CTLA-4 effectively enhances the infiltration of cytotoxic and helper T cells into the tumor microenvironment (Fig.~\ref{Fig2}F and G). Concurrently, these treatments reduce the density of dendritic cells and regulatory T cells (Fig.~\ref{Fig2}E and H). Moreover, the combined anti-PD-L1/CTLA-4 strategy elicits a more pronounced therapeutic effect (Fig.~\ref{Fig2}E--H). This synergistic regulation suggests that immunotherapy not only invigorates the anti-tumor immune response but also mitigates the immunosuppressive nature of the tumor microenvironment.

\begin{figure}[htbp] 
	\centering
	\includegraphics[width=0.95\textwidth]{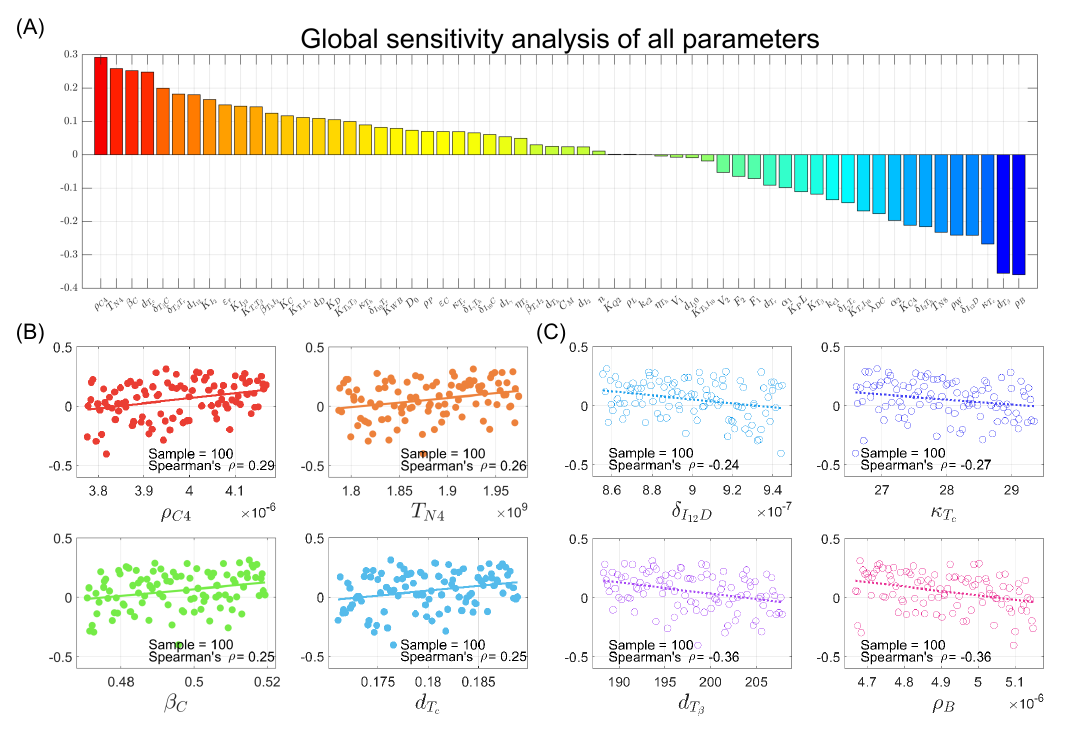}  
	\caption{Global sensitivity analysis of the tumor-immune system. (A) Spearman rank correlation analysis between model parameters and tumor growth rate. (B-C) Scatter plots and linear regression fittings for the four parameters exhibiting the most significant positive (B) and negative (C) correlations with tumor growth rate.}
	\label{Fig3}
\end{figure}

To further probe the model's robustness and the sensitivity of its outputs to parameter variations, we conducted a global sensitivity analysis. We randomly sampled all parameters within $\pm 5\%$ of their baseline values to generate $100$ parameter sets, simulating tumor proliferation dynamics for each. The tumor growth rate was estimated from the logarithmic time course of tumor cell counts. We utilized the Spearman rank correlation coefficient between parameter values and tumor growth rate to characterize parameter sensitivity. The results of the global sensitivity analysis are depicted in Fig.~\ref{Fig3}A.

Sensitivity analysis identified four parameters that are positively correlated with tumor growth rate (Fig.~\ref{Fig3}B): the expression density of CTLA-4 ($\rho_{C_4}$), the baseline level of na\"{i}ve CD4+ T cells ($T_{N4}$), the intrinsic tumor proliferation rate ($\beta_C$), and the death rate of cytotoxic T cells ($d_{T_c}$). Biologically, elevated CTLA-4 expression suppresses T cell activation and impairs immune surveillance, promoting an immunosuppressive microenvironment. A higher baseline of na\"{i}ve CD4+ T cells supplies more precursors for regulatory T cells (Tregs), thereby expanding the immunosuppressive population. In addition, an increased tumor proliferation rate directly accelerates tumor growth, while a higher death rate of cytotoxic T cells reduces the effector pool, diminishing anti-tumor cytotoxicity.

Conversely, four parameters showed a strong negative correlation with tumor growth rate (Fig.~\ref{Fig3}C): the expression density of B7 ($\rho_B$), the degradation rate of TGF-$\beta$ ($d_{T_{\beta}}$), the differentiation rate of cytotoxic T cells ($\kappa_{T_c}$), and the production rate of IL-12 by dendritic cells ($\delta_{I_{12}D}$). Mechanistically, high B7 expression enhances T cell activation and proliferation via CD28 co-stimulation, strengthening the anti-tumor response. Faster degradation of TGF-$\beta$ relieves its inhibitory effect on T cells, helping sustain their effector functions. Furthermore, an increased differentiation rate of cytotoxic T cells directly expands the effector population to improve tumor clearance, and elevated IL-12 production by dendritic cells drives the differentiation of both helper and cytotoxic T cells, supporting an effective immune response.

\subsection{Influence of immune checkpoints on the dynamic evolution of the tumor-immune system}

\begin{figure}[htbp]
	\centering
	\includegraphics[width=0.95\textwidth]{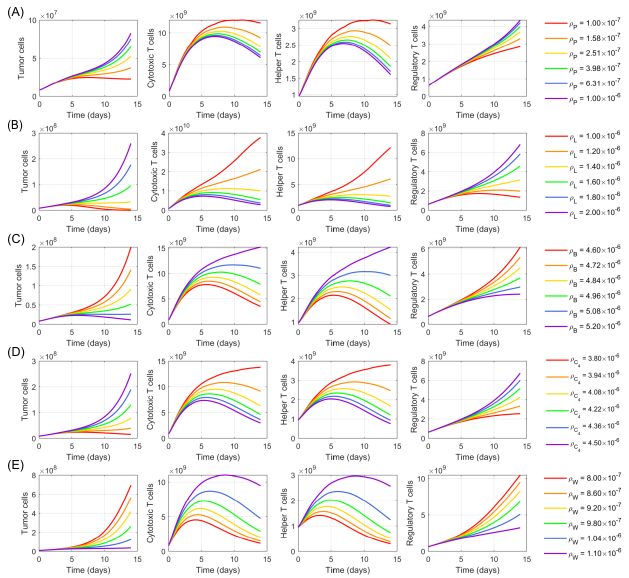}  
	\caption{Impact of immune checkpoint protein expression densities on tumor-immune dynamics. (A-B) Evolution of the tumor-immune system under varying PD-1/PD-L1 expression levels during anti-PD-L1 monotherapy. (C-E) Evolution of the tumor-immune system under varying B7/CD28/CTLA-4 expression levels during anti-CTLA-4 monotherapy.}
	\label{Fig4}
\end{figure}

To elucidate the dynamic regulatory effects of key proteins within the PD-1/PD-L1 and B7/CD28/CTLA-4 pathways on the tumor microenvironment, we simulate the system's evolution under varying physiological expression densities of PD-1 ($\rho_P$), PD-L1 ($\rho_L$), CD28 ($\rho_W$), CTLA-4 ($\rho_{C_4}$), and B7 ($\rho_B$). Specifically, to quantify the impact of PD-1 and PD-L1 densities on the efficacy of anti-PD-L1 monotherapy, we performed numerical simulations across six distinct levels of $\rho_P$ (ranging from $10^{-7}$ to $10^{-6}\ \text{nmol L}^{-1}$) and $\rho_L$ (ranging from $1\times 10^{-6}$ to $2\times 10^{-6}\ \text{nmol L}^{-1}$). The results indicate that an increase in $\rho_P$ accelerates tumor proliferation, marginally increases the regulatory T cell population, and markedly suppresses cytotoxic and helper T cell levels (Fig.~\ref{Fig4}A). This suggests that elevated PD-1 surface abundance hastens tumor-immune escape. Conversely, at low $\rho_L$ levels, cytotoxic and helper T cells proliferate robustly, thereby restraining tumor progression while maintaining regulatory T cells at low levels (Fig.~\ref{Fig4}B). However, under high $\rho_L$ conditions, regulatory T cells expand markedly, effector T cell growth is inhibited, and the tumor exhibits an approximately exponential growth trend (Fig.~\ref{Fig4}B).

Similarly, we evaluated the B7/CD28/CTLA-4 axis by varying $\rho_B$, $\rho_{C_4}$, and $\rho_W$ across 6 levels within the ranges of $4.6 \times 10^{-6}$ -- $5.2 \times 10^{-6}\ \text{nmol L}^{-1}$, $3.8 \times 10^{-6}$ -- $4.5 \times 10^{-6}\ \text{nmol L}^{-1}$, and $8.0 \times 10^{-7}$ -- $1.1 \times 10^{-6}\ \text{nmol L}^{-1}$, respectively. Numerical results demonstrate that increasing B7 expression density ($\rho_B$) on dendritic cells enhances the infiltration of cytotoxic and helper T cells, thereby inhibiting tumor growth (Fig.~\ref{Fig4}C). In contrast, elevating the CTLA-4 expression density ($\rho_{C_4}$) leads to rapid proliferation of both tumor cells and regulatory T cells (Fig.~\ref{Fig4}D). Furthermore, increasing CD28 expression density ($\rho_W$) markedly enhances effector T cell infiltration, which in turn suppresses tumor burden and regulatory T cell expansion (Fig.~\ref{Fig4}E). Together, these results show that tumor progression is governed by the balance between these opposing signals: while elevated PD-1, PD-L1, and CTLA-4 shift the microenvironment toward a Treg-dominated, immunosuppressive state, abundant B7 and CD28 promote effector T cell infiltration and sustain tumor control.

\begin{figure}[htbp]
	\centering
	\includegraphics[width=0.95\textwidth]{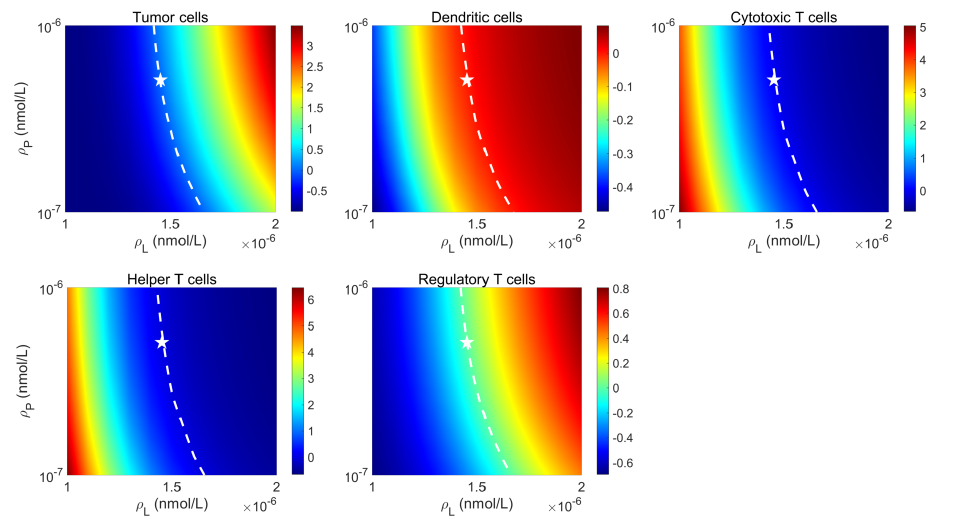}  
	\caption{Cooperative regulation of tumor-immune interactions by PD-1 and PD-L1 expression. The star ($\star$) indicates the default parameter set. The white dotted lines connect the parameter combinations at which the corresponding cell population reaches the same cell count as at the default parameter set ($\star$). Color bars show the values of $\varphi^i$ for each cell type $i$.}
	\label{Fig5}
\end{figure}

To systematically analyze the coordinated regulation of the PD-1/PD-L1 pathway, we conducted a two-parameter bifurcation analysis on $\rho_L$ and $\rho_P$. We introduced a relative variation index defined as:
\begin{equation}
	\varphi^i(\rho_P, \rho_L) = \frac{N^i_{\text{end}}(\rho_P, \rho_L)-N^i_{\text{end}}(\rho_P^*, \rho_L^*)}{N^i_{\text{end}}(\rho_P^*, \rho_L^*)}, 
\end{equation} 
where $N^i_{\text{end}}(\rho_P, \rho_L)$ denotes the final population of cell type $i$ under parameter set $(\rho_P, \rho_L)$, and $(\rho_P^*, \rho_L^*)$ represents the baseline parameter values. Here, $\varphi^i > 0$ indicates population expansion, while $\varphi^i < 0$ indicates reduction. The heatmaps reveal that simultaneous increases in $\rho_L$ and $\rho_P$ lead to a gradual accumulation of tumor cells, dendritic cells, and regulatory T cells, accompanied by a decline in cytotoxic and helper T cells (Fig.~\ref{Fig5}). This highlights the mechanism of PD-1/PD-L1-mediated immunosuppression: tumor cells upregulate PD-L1 to bind T-cell surface PD-1, thereby not only directly inhibiting effector T cell infiltration but also fostering an immunosuppressive microenvironment. The consequent expansion of regulatory T cells further dampens the anti-tumor immune response, ultimately facilitating immune escape.

\begin{figure}[htbp]
	\centering
	\includegraphics[width=0.95\textwidth]{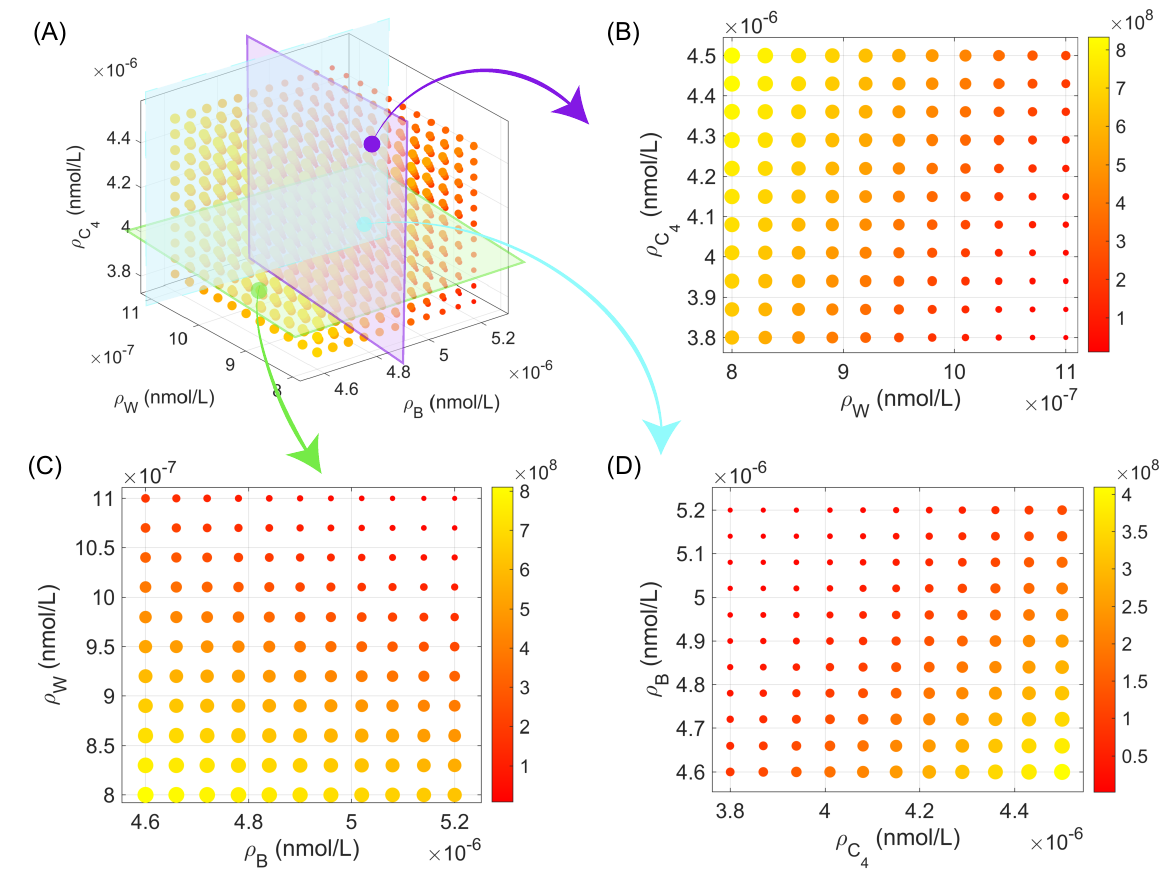}  
	\caption{Influence of B7/CD28/CTLA-4 pathway kinetics on tumor dynamics. (A) Final tumor cell count map within the parameter space ($\rho_W$, $\rho_{B}$, $\rho_{C_4}$). (B) Tumor burden varying with ($\rho_W$, $\rho_{C_4}$). (C) Tumor burden varying with ($\rho_{B}$, $\rho_{W}$). (D) Tumor burden varying with ($\rho_{C_4}$, $\rho_{B}$). }
	\label{Fig6}
\end{figure}

To investigate the competitive interplay within the B7/CD28/CTLA-4 pathway, we varied $\rho_B$, $\rho_{C_4}$, and $\rho_W$ within their physiological ranges. Fig.~\ref{Fig6}A illustrates the sensitivity of the final tumor burden to these three parameters. With $\rho_B$ held at its baseline, the final tumor count decreases as CD28 expression density ($\rho_W$) increases, but rises with increasing CTLA-4 expression density ($\rho_{C_4}$) (Fig. \ref{Fig6}B). When $\rho_{C_4}$ is fixed, simultaneous increases in $\rho_W$ and $\rho_B$ synergistically reduce the final tumor burden (Fig.~\ref{Fig6}C). Conversely, with fixed $\rho_W$, tumor burden correlates positively with $\rho_{C_4}$ and negatively with $\rho_B$ (Fig.~\ref{Fig6}D). These results demonstrate that the competitive binding of CD28 and CTLA-4 to B7 exerts opposing effects on tumor progression. Specifically, high CD28 surface abundance amplifies T cell activation and proliferation, leading to tumor reduction, whereas high B7 expression can effectively mitigate the inhibitory signals induced by CTLA-4 upregulation.

\subsection{Analysis of antitumor efficacy under different combined treatment regimens}
\label{sec:3.3}

To investigate the impact of drug administration scheduling on therapeutic efficacy, we designed two sets of comparative experiments, keeping the total dosage constant. The first set explores the influence of dosing intervals (frequency), while the second examines the effect of dosage distribution (strategy). To quantify the impact of these regimens on tumor progression, we defined a therapeutic efficacy index $\psi_i$:
\begin{equation}
\psi_i = \frac{C^*_{\text{end}} - C^i_{\text{end}}}{C_{\text{end}}^*},
\end{equation} 
where $C^*_{\text{end}}$ represents the final tumor cell count under the standard baseline regimen, and $C^i_{\text{end}}$ denotes the count for the $i$-th experimental regimen. The standard baseline regimen is the schedule used in the murine experiment: five equal injections on days 0, 3.5, 7, 10.5, and 15 (total dose $D_0$). Every regimen in this subsection delivers the same total dose $D_0$. A value of $\psi_i > 0$ indicates that the $i$-th regimen yields superior tumor inhibition compared to the baseline, whereas $\psi_i < 0$ implies diminished efficacy. For all regimens considered in this subsection, the three pharmacokinetic parameters of each drug were varied within $\pm 10\%$ of their nominal values, and 100 parameter sets were generated by Latin hypercube sampling. The same 100 sets were applied to both drugs. Every set was used to evaluate the standard regimen ($C^*_{\text{end}}$) and the regimen under evaluation ($C^i_{\text{end}}$) with the same parameter values, so that each $\psi_i$ is an internally consistent comparison. The differences between the two drugs under a given regimen were assessed by a paired $t$-test ($^{*}p<0.05$, $^{**}p<0.01$, $^{***}p<0.001$).

\begin{figure}[htbp]
	\centering
	\includegraphics[width=0.95\textwidth]{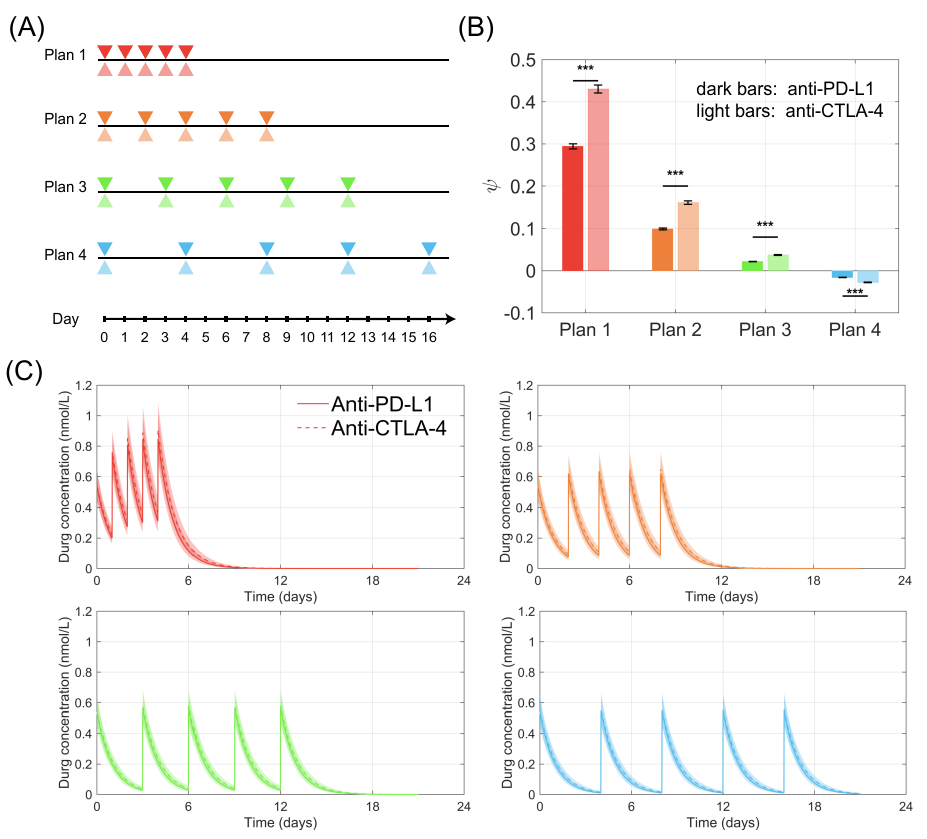}  
	\caption{Impact of dosing intervals on tumor growth dynamics. (A) Schematic of dosing intervals. All plans administer the same total dose per drug, in five equal injections per plan. Plan 1: Continuous (daily) administration. Plan 2: Every 2 days. Plan 3: Every 3 days. Plan 4: Every 4 days. (B) Relative therapeutic efficacy ($\psi$) of different regimens compared to the baseline. Darker shades: Anti-PD-L1; Light shades: Anti-CTLA-4. Error bars indicate 95\% confidence intervals over 100 simulations, and asterisks indicate a significant difference between the two drugs under the same regimen. (C) Pharmacokinetic profiles corresponding to the dosing regimens. Shaded regions indicate the range of the 100 simulations.}
	\label{Fig7}
\end{figure}

\textbf{Impact of Dosing Intervals.} We established four treatment regimens with varying intervals (Fig. \ref{Fig7}A) and assessed efficacy based on the tumor burden on day 21. Numerical simulations indicate that for both anti-PD-L1 and anti-CTLA-4 monotherapies, a high-frequency (continuous) dosing strategy is more effective at controlling tumor growth (Fig. \ref{Fig7}B). Conversely, extending the dose interval leads to a decline in therapeutic outcome (Fig. \ref{Fig7}B). The pharmacokinetic profiles (Fig. \ref{Fig7}C) reveal the mechanism: the daily-dosing strategy facilitates a rapid accumulation of plasma drug concentration in the early phase. Although interval dosing strategies may maintain drug exposure over a longer total period, they suffer from lower peak concentrations and ``valleys'' in drug levels, which compromise the suppression of rapid tumor proliferation. 

\begin{figure}[htbp]
	\centering
	\includegraphics[width=0.95\textwidth]{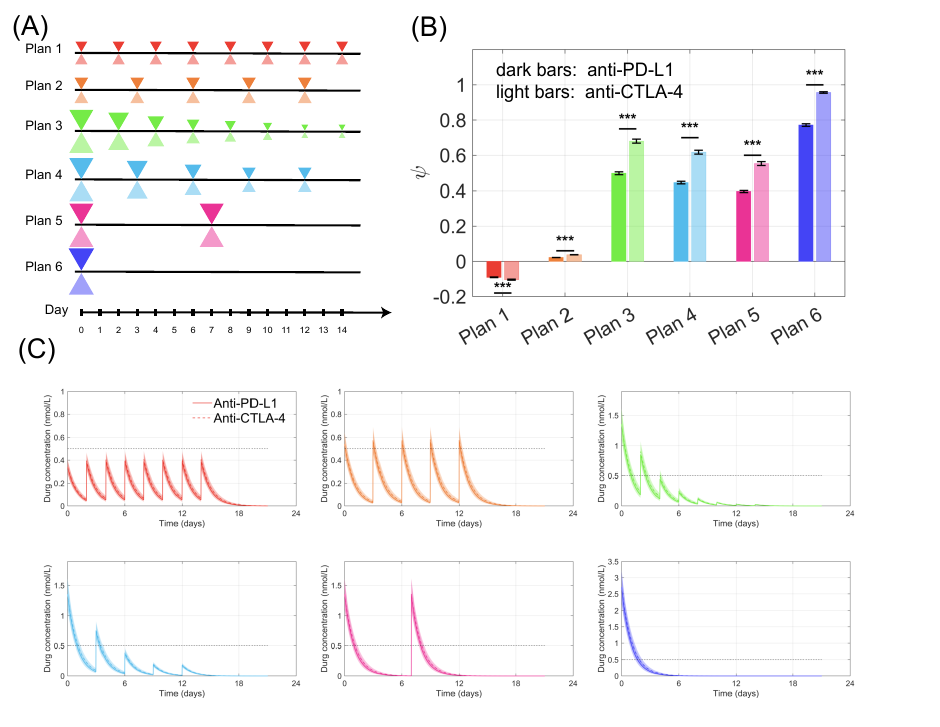}  
	\caption{Impact of dosage distribution strategies on tumor growth. (A) Schematic of administration strategies with identical total dosage. Plans 1--2: Uniform dosage at different intervals. Plans 3--4: Decremental (front-loaded) strategies, where the initial dose is $50\%$ of the total, followed by halving subsequent doses, and the last two doses are the same to maintain the total dose. Plan 5: High-dose weekly strategy. Plan 6: Maximum-dose (single bolus) strategy. (B) Relative therapeutic efficacy ($\psi$) of different strategies compared to the baseline. Darker shades: Anti-PD-L1; Light shades: Anti-CTLA-4. Error bars indicate 95\% confidence intervals over 100 simulations, and asterisks indicate a significant difference between the two drugs under the same regimen. (C) Pharmacokinetic profiles for the six strategies. Shaded regions indicate the range of the 100 simulations.}
	\label{Fig8}
\end{figure}

\textbf{Impact of Dosing Strategies.} We further evaluated six dosage distribution plans (Fig. \ref{Fig8}A). Simulation results demonstrate that a ``maximum-dose'' (single bolus) strategy provides the most immediate tumor control (Fig. \ref{Fig8}B). While the uniform administration strategy (constant dose) shows no significant deviation from the standard baseline, the decremental (front-loaded) administration strategy substantially improves therapeutic efficacy compared to the uniform approach (Fig. \ref{Fig8}B). The pharmacokinetic analysis (Fig. \ref{Fig8}C) explains this trade-off: the maximum-dose strategy achieves the highest peak concentration but results in rapid clearance (depletion within 1 week). Uniform administration sustains exposure but at strictly lower levels. Crucially, the decremental strategy combines the benefits of both: it secures a high drug concentration during the critical early phase to suppress initial tumor growth, while maintaining sufficient drug exposure in the tail to prevent recurrence. This suggests that administering a higher loading dose at the onset of therapy is a viable strategy to enhance antitumor efficacy. Under the regimens considered here, the relative improvement over the respective standard regimen is larger for anti-CTLA-4 than for anti-PD-L1 in most cases (Plans 1--3 of Fig.~\ref{Fig7} and Plans 2--6 of Fig.~\ref{Fig8}), whereas the opposite ordering is found for the two regimens whose efficacy falls below their own standard baseline (Plan 4 of Fig.~\ref{Fig7} and Plan 1 of Fig.~\ref{Fig8}). These results indicate that therapies targeting early T-cell activation (anti-CLTA-4) are markedly more sensitive to temporal dose scheduling than those relieving peripheral exhaustion (anti-PD-L1), suggesting that optimizing administration dynamics yields substantially higher therapeutic gains during the priming phase.

\begin{figure}[htbp]
\centering
\includegraphics[width=0.95\textwidth]{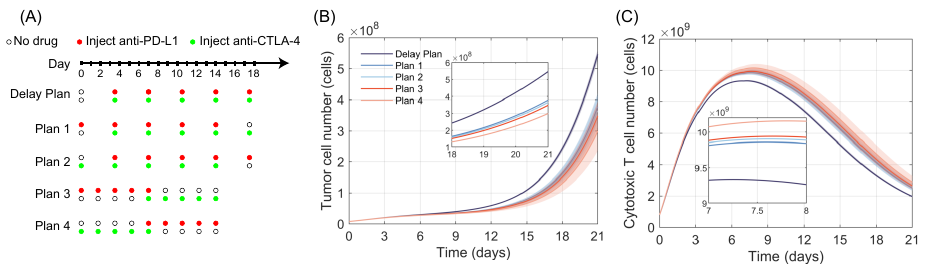}  
\caption{Impact of treatment timing and sequencing on the tumor microenvironment ecology. (A) Schematic of administration schedules. Red dots: Anti-PD-L1 injections; Green dots: Anti-CTLA-4 injections. (B) Tumor cell growth dynamics under different schedules. (C) Cytotoxic T cell population dynamics under different schedules. The solid lines in the subgraph show a local enlargement of the average values from one hundred simulations, and the shaded regions indicate the range of the 100 simulations.}
\label{Fig9}
\end{figure}

\textbf{Optimization of Combined Treatment Sequencing.} Finally, we analyzed the impact of scheduling and sequencing in combination therapies (Fig. \ref{Fig9}A). Numerical results indicate that initiating treatment one cycle earlier markedly improves tumor control and enhances T cell immune infiltration (Fig. \ref{Fig9}B--C); however, the specific order of early initiation (whether anti-PD-L1 or anti-CTLA-4 is given first) showed no significant difference in this concurrent setting. Notably, in the alternating administration protocols, the anti-CTLA-4 $\rightarrow$ anti-PD-L1 sequence suppressed tumor burden more effectively than the reverse sequence (anti-PD-L1 $\rightarrow$ anti-CTLA-4). Furthermore, this sequence maintained a more prolonged cytotoxic T cell response (Fig. \ref{Fig9}B--C).

\begin{figure}[htbp]
\centering
\includegraphics[width=0.95\textwidth]{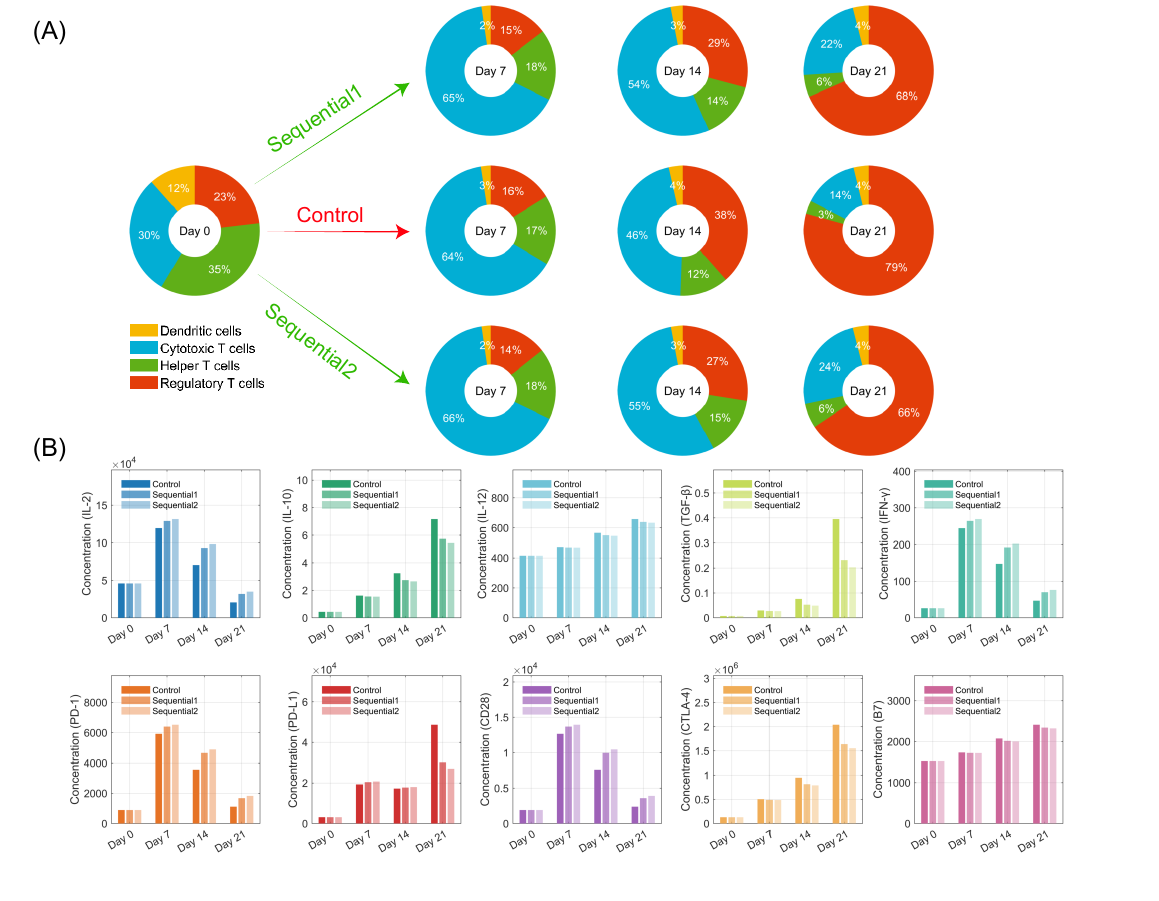}
\caption{The dynamic changes of the tumor microenvironment under the two sequential treatments and in the untreated control group. Sequential1: anti-PD-L1 in the first week followed by anti-CTLA-4 in the second week; Sequential2: the reverse order. (A) Comparison of the proportions of immune cells at 0, 7, 14, and 21 days. (B) Comparison of cytokine and cell surface protein concentrations at 0, 7, 14, and 21 days.}
\label{Fig10}
\end{figure}

To further determine how the sequential schedules reshape the tumor microenvironment to inhibit tumor growth, we compared the two sequential schedules with the untreated control group (Fig. \ref{Fig10}). The three groups were simulated for 21 days, and the immune cell composition, the cytokine concentrations and the surface protein levels were recorded on days 0, 7, 14, and 21 (Fig. \ref{Fig10}A--B). Panel A shows that both sequential schedules effectively suppressed the expansion of regulatory T cells during the two weeks of treatment and increased the numbers of cytotoxic T cells and helper T cells. In the week after the end of treatment, the further proliferation of tumor cells led to the formation of an immunosuppressive environment, and both sequential schedules still preserved a certain number of cytotoxic T cells. Panel B shows in detail how the sequential schedules reshape the components of the microenvironment. Compared with the control group, the sequential schedules markedly limited the early accumulation of TGF-$\beta$ and IL-10, and effectively promoted the production of IL-2 and IFN-$\gamma$. The effect is even more pronounced at the level of the cell surface proteins that the drugs act on directly. Because the two drugs promote T cell activation, the concentrations of PD-1 and PD-L1 rose slightly in the early phase. 

In contrast, the concentration of CTLA-4 decreased, since regulatory T cells are its main source and their expansion was suppressed under the sequential schedules. In the third week, the tumor cells expanded rapidly, and the TGF-$\beta$ in the microenvironment promoted the differentiation of regulatory T cells. This led to a large accumulation of PD-L1 and CTLA-4 in the microenvironment, which is also the main reason for the late tumor escape. The two sequential schedules also differ from each other. Giving anti-CTLA-4 in the first week and anti-PD-L1 in the second week maintained a higher proportion of cytotoxic T cells and a higher concentration of IFN-$\gamma$ than the reverse order. These results indicate that the sequential schedules attenuate the immunosuppressive remodeling of the tumor microenvironment, and that priming with anti-CTLA-4 before anti-PD-L1 therapy makes more effective use of the two pathways.

\subsection{Analysis of combined therapeutic efficacy under different dosage regimens}

\begin{figure}[htbp]
	\centering
	\includegraphics[width=0.9\textwidth]{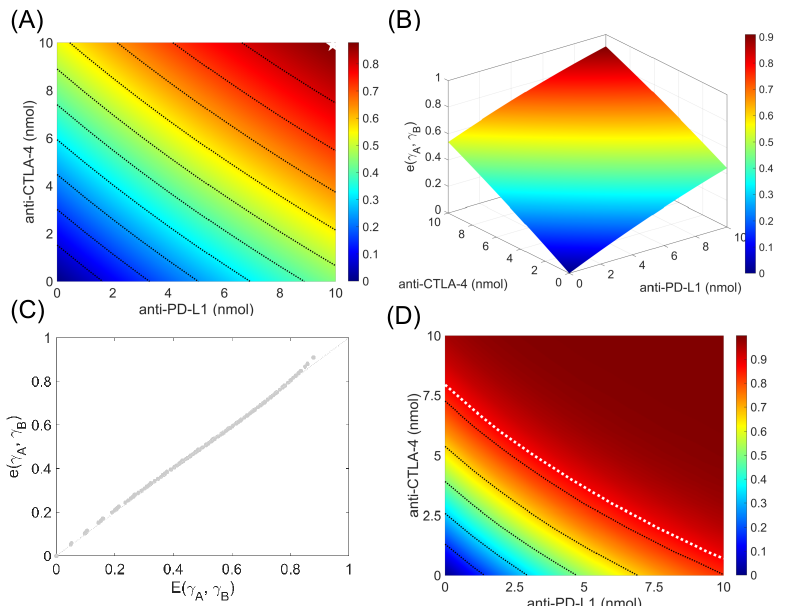}  
	\caption{Optimization of drug dosage for combined treatment efficacy. (A) Heatmap of treatment efficacy under varying combinations of drug dosages $(\gamma_A, \gamma_B)$ ranging from $0$ to $10$ nmol. The white star marks the point of maximum efficacy. (B) The fitted quadratic response surface. (C) Scatter plot showing the deviation between numerical simulation results and the response surface model predictions. (D) Efficacy heatmap under the decremental strategy. The white dotted line represents the efficacy isoline corresponding to the maximum effect marked in (A).}
	\label{Fig11}
\end{figure}

To quantify the dose-response relationship in combination therapy, we systematically varied the total dosages of anti-PD-L1 ($\gamma_A$) and anti-CTLA-4 ($\gamma_B$) to investigate their joint anti-tumor effects. We defined the drug combination efficacy function as:
\begin{equation}
E(\gamma_A,\gamma_B) = \frac{C_{\text{end}}(0,0)-C_{\text{end}}(\gamma_A,\gamma_B)}{C_{end}(0,0)},
\end{equation}
where $C_{\text{end}}(0,0)$ represents the final tumor cell count in the untreated vehicle group, and $C_{\text{end}}(\gamma_A,\gamma_B)$ denotes the count under a specific dosage combination $(\gamma_A, \gamma_B)$. The resulting two-dimensional heatmap (Fig. \ref{Fig11}A) depicts the combination efficacy $E(\gamma_A, \gamma_B)$ defined above. Numerical results indicate a monotonic increase in the therapeutic effect with increasing dosage. When both drugs are administered at the maximum dose of 10 nmol, the final tumor burden is reduced by $87\%$, confirming that dose escalation effectively suppresses tumor growth.

To explicitly characterize this nonlinear relationship, we fitted the simulation data to a quadratic response surface model (Fig. \ref{Fig11}B):
\begin{equation}
e(\gamma_A,\gamma_B) = a_1\gamma_A + a_2\gamma_B + a_3\gamma_A^2 + a_4\gamma_A\gamma_B + a_5\gamma_B^2,
\end{equation}
with coefficients $a_1 = 5.89\times10^{-2}, a_2 = 5.34\times10^{-2}, a_3 = -5.25\times10^{-4}, a_4 = -7.22\times10^{-4}, a_5 = -8.88\times10^{-4}$. We validated this approximation by comparing the calculated efficacy against the predicted values for 100 random dosage sets (Fig. \ref{Fig11}C). The high consistency confirms that the quadratic model accurately predicts combined efficacy.

While increasing total dosage improves outcomes, the ``maximum-dose'' strategy identified in Section \ref{sec:3.3} carries a risk of severe toxicity. To mitigate potential side effects, we explored the ``decremental strategy'' (as defined in the previous section) applied to the dual-drug regimen. In Fig.~\ref{Fig11}D, the white dotted line represents the iso-efficacy contour (isoline) of equivalent efficacy, marking the boundary at which the optimized decremental strategy achieves the same maximum therapeutic effect as the high-dose standard. Beyond this boundary, further dose increases yield negligible marginal gains. Consequently, this optimized strategy enables identification of a minimum effective dose that maintains maximal efficacy while reducing total drug consumption and potential toxicity.

\begin{figure}[htbp]
	\centering
	\includegraphics[width=0.5\textwidth]{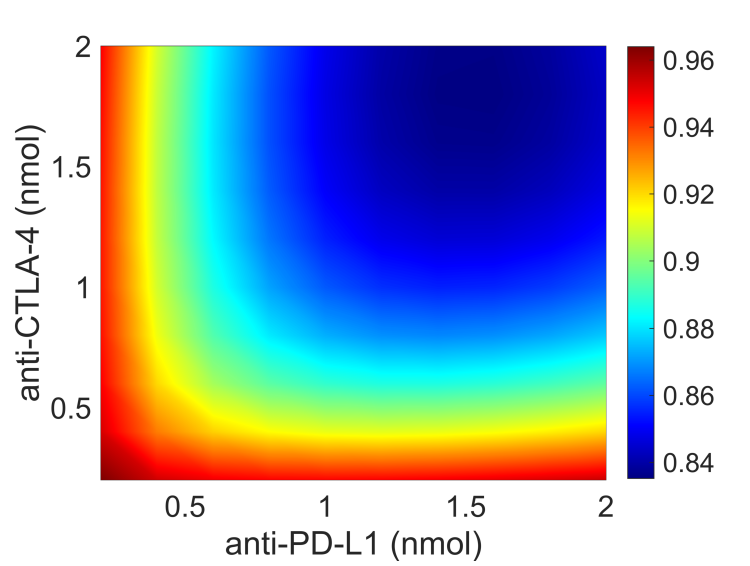}
	\caption{Combination Index (CI) analysis characterizing the synergistic relationship between anti-PD-L1 and anti-CTLA-4 across varying dosages.}
	\label{Fig12}
\end{figure}

To quantitatively evaluate the nature of the interaction between anti-PD-L1 and anti-CTLA-4, we utilized the Bliss Independence model to calculate the Combination Index (CI):
\begin{equation}
	\mathrm{CI}(\gamma_A,\gamma_B) = \frac{\Gamma_{Q_1}(\gamma_A) + \Gamma_{Q_2}(\gamma_B)-\Gamma_{Q_1}(\gamma_A)\Gamma_{Q_2}(\gamma_B)}{E(\gamma_A,\gamma_B)},
\end{equation}
where $\Gamma_{Q_i}(\gamma) = \dfrac{C_{\text{end}}(0)-C_{\text{end}}(\gamma)}{C_{\text{end}}(0)}$ represents the fractional tumor inhibition on day 21 when single drug $Q_i$ is administered at a dose of $\gamma$. The CI index serves as a metric for drug interaction: $\mathrm{CI} > 1$, $\mathrm{CI} = 1$, and $\mathrm{CI} < 1$ indicate antagonism, additivity, and synergy, respectively. The results show that the CI ranges from $0.84$ to $0.96$ across the tested range (Fig.~\ref{Fig12}), i.e., exhibit mild but consistent synergy. This synergy has a mechanistic counterpart: the two drugs act on different arms of T cell regulation. Anti-CTLA-4 relieves the competition for B7 and thereby strengthens the costimulatory signal of the B7/CD28 axis, while anti-PD-L1 weakens the inhibitory signal of the PD-1/PD-L1 axis. At low monotherapy doses, synergy is moderate. As the dosage increases, the synergistic effect intensifies until it reaches a saturation threshold (above $1$ nmol), at which point the $\mathrm{CI}$ stabilizes. This suggests that in clinical protocols, dosage selection should be calibrated to exploit this synergistic plateau, ensuring robust efficacy without unnecessary overdose.

\section{Discussion}
\label{Sec4}

Cancer remains one of the most severe malignant diseases threatening human health, and the interplay between the tumor and the immune system governs the dynamic progression of the disease \cite{Lv.FrontImmunol.2022}. While conventional therapies such as radiotherapy and chemotherapy can effectively curb tumor progression, acquired resistance and relapse remain critical clinical challenges. Targeted therapies effectively reduce tumor burden in specific populations but often lead to rapid recurrence upon target mutation. In recent years, immune checkpoint blockade (ICB) therapies focusing on PD-1, PD-L1, and CTLA-4 have revolutionized cancer treatment paradigms \cite{Harris.NatRevCancer.2024, Gaynor.SeminCancerBiol.2022, Burstein.NEnglJMed.2024}. Clinical studies have demonstrated the remarkable efficacy of these therapies in melanoma, small cell lung cancer, and gastric cancer \cite{Bagchi.AnnuRevPathol-Mech.2021, Yang.WorldJGastroentero.2024}. Moreover, recent findings highlight breakthroughs in dual ICB strategies combining anti-PD-L1 and anti-CTLA-4 for breast cancer treatment. These therapies are, however, accompanied by immune-related adverse events (irAEs), which are more frequent under combined blockade than under the corresponding monotherapies and may persist long after treatment cessation \cite{Fletcher.JImmunotherCancer.2024}. Their attribution is further complicated by the irAEs reported in the placebo arms of ICI trials \cite{Zhou.EurJCancer.2024}; either way, toxicity constrains the dose that can be safely delivered, which motivates schedules that preserve efficacy at a lower cumulative exposure.

In this paper, we established a system of ordinary differential equations to elucidate the interaction between tumors and the immune microenvironment. This multiscale model integrates the dynamics of cellular populations, cytokine networks, and cell surface protein kinetics, specifically incorporating the mechanistic effects of two immune checkpoint inhibitors on tumor evolution. We calibrated the model parameters using murine experimental data from \cite{Lal.BreastCancerRes.2021} and systematically explored the impact of pathway protein expression levels and drug administration protocols on disease progression.

Numerical results indicate that the co-expression of PD-1 and PD-L1 markedly suppresses T cell function, leading to uncontrolled tumor proliferation. The B7/CD28/CTLA-4 pathway exhibits a distinct competitive regulatory mechanism: high CTLA-4 expression exacerbates CD28-mediated competitive inhibition, resulting in increased final tumor burden, whereas upregulated B7 expression can effectively mitigate this immunosuppressive effect. Through simulations of various administration regimens, we quantified the influence of dosing intervals and strategies. The results demonstrate that shortening the dosing interval and increasing the initial loading dose can effectively enhance therapeutic efficacy. In combined regimens, initiating treatment one cycle earlier promotes T cell infiltration and suppresses early tumor expansion. Notably, in alternating sequences, the ``Anti-CTLA-4 followed by Anti-PD-L1'' protocol sustains a more prolonged T cell response compared to the reverse sequence. A comparison with the untreated control group shows how the sequential schedules reshape the microenvironment. Both schedules restrain the expansion of regulatory T cells and limit the early accumulation of TGF-$\beta$ and IL-10, while the production of IL-2 and IFN-$\gamma$ is promoted. After the drugs are withdrawn, the rapid regrowth of the tumor restores an immunosuppressive microenvironment in which PD-L1 and CTLA-4 accumulate to high levels, and this late remodeling is the main cause of the tumor escape. Furthermore, dose-response analysis reveals that dual-drug therapy consistently exhibits a synergistic relationship, suggesting that efficacy scales non-linearly with combined dosages.

Mathematical modeling has become an indispensable tool for analyzing the tumor microenvironment (TME). Recent works have made significant contributions: \cite{Liao.MathBiosci.2024} built a model of combined radiation and anti-PD-L1 therapy. Besides the PD-1/PD-L1 pathway, this model includes the TGF-$\beta$ signaling pathway that regulates the T cell axis. That study focused on the long-term efficacy of several preset protocols, namely whether the tumor is eliminated or persists and how the treatment order affects relapse. The present model instead focuses on the short-term evolution of the tumor microenvironment after drug administration, and can therefore provide more timely treatment recommendations. \cite{Lai.PNAS.2018} built a mathematical model of BET inhibitor and anti-CTLA-4 combination therapy for breast cancer. That model revealed the quantitative relationship between the drug doses and tumor progression. In the present study, a series of comparative experiments examines different administration protocols for the two drugs under dual blockade, and further explores the optimization of the two doses under a decremental strategy. \cite{Ma.JMathBiol.2023} focused on the heterogeneity of the tumor cell population and of the T cell response, together with the modeling of the PD-1/PD-L1 pathway. The authors used this model to compare continuous dosing with intermittent, adaptive dosing, and derived an optimized adaptive treatment scheme. The present model further incorporates pharmacokinetics to optimize the treatment strategy. Compared with the above models, the model established in this paper can simulate the disease progression under dual immunotherapy and present the real-time dynamics of each component of the microenvironment after drug administration.

Despite these insights, several limitations remain in the proposed model. First, we simplified the crosstalk between the PD-1/PD-L1 and B7/CD28/CTLA-4 pathways; biologically, B7 proteins expressed on dendritic cells can also bind to PD-L1 to inhibit T cell activation \cite{Topalian.CancerCell.2015}. Second, the model assumes a homogeneous tumor population, whereas tumor heterogeneity and the unlimited proliferative potential of cancer cells enable the rapid iteration of new phenotypes \cite{Hanahan.Cell.2011}. The conversion between the simulated cell counts and the tumor volume also relies on a constant cell density, $\rho = 8\times10^4$ cells/mm$^3$. This assumption becomes questionable in the later stages of tumor development, since large tumors frequently contain necrotic and hypoxic regions together with a densely packed rim. The cell counts of the mouse tumors converted under this assumption therefore carry a certain error, which has a small effect on the parameter calibration performed on this basis and on the subsequent numerical experiments. Third, the model is formulated in a single compartment, so that the priming phase of T cell activation and the effector phase of tumor immunity are treated as taking place at the same location. The transport of T cells between these compartments is not considered. This simplification essentially shortens the time required for T cells to exert their immune effect, and therefore increases the immune strength gained after the administration of anti-CTLA-4. This partly explains why, among the two monotherapies examined in Section \ref{sec:3.3}, anti-CTLA-4 shows a larger response amplitude to the dosing regimens. Finally, the optimization is based on antitumor efficacy alone. Immune-related adverse events are not taken into account, and the total dose is not penalized beyond its availability, so the regimens identified in the Results are efficacy-optimal candidates whose safety remains to be evaluated.

Future work will focus on optimizing the model to address these issues. For the complex relationship between the two pathways, the mechanism of B7 binding can be incorporated into the inhibition function of the PD-1/PD-L1 pathway. For the heterogeneity and the positional differences of tumor cells, multi-omics data can be used to determine the distribution of cancer cells, and variables describing their spatial position and heterogeneity can be introduced \cite{Lei.SciChinaMath.2020, Ma.JMathBiol.2023}. The calibration can also be refined using published data on the number of mouse tumor cells, which avoids the error introduced when the tumor volume is converted into cell counts. To describe the activation of T cells more faithfully, a multi-compartment model can be adopted, or a delay parameter can be introduced into the activation process. Finally, a penalty function for immune-related adverse events can be designed and added to the equations.

In summary, we developed a multiscale mathematical model of tumor-immune dynamics to evaluate and optimize dual checkpoint blockade in breast cancer. Calibrated against experimental and clinical data, this computational framework not only elucidates the nonlinear interactions governing immune escape, but also provides a quantitative rationale for scheduling combinational regimens. By bridging molecular kinetics with population-level tumor response, this work offers actionable insights into designing more effective and patient-tailored immunotherapy protocols.

\section*{Acknowledgments}
This work is supported by the National Natural Science Foundation of China (NSFC 12331018).

\section*{ORCID}

\noindent Zhifei Wei - \url{https://orcid.org/0009-0008-5688-0154} \\
\noindent Chenghang Li - \url{https://orcid.org/0009-0008-4290-221X} \\
\noindent Jinzhi Lei - \url{https://orcid.org/0000-0002-2670-6760}

\bibliographystyle{ws-ijb}
\bibliography{reference} 

\end{document}